\documentclass[
  journal=aelccp,
  manuscript=letter,
  layout=traditional
]{achemso}

\usepackage[version=4]{mhchem}
\usepackage{amsmath}
\usepackage{amssymb}
\usepackage{booktabs}
\usepackage{graphicx}
\usepackage{siunitx}
\usepackage{xcolor}
\usepackage{microtype}
\usepackage{url}
\usepackage{tabularx}

\SectionNumbersOff

\newcommand{\placeholderfigure}[2][0.23\textheight]{%
  \fbox{%
    \parbox[c][#1][c]{0.92\linewidth}{%
      \centering\small\textbf{Figure placeholder}\\[4pt]
      #2
    }%
  }%
}
\newcommand{\safegraphic}[3][\linewidth]{%
  \IfFileExists{#2}{\includegraphics[width=#1]{#2}}{\placeholderfigure{#3\\[4pt]\texttt{\detokenize{#2}}}}%
}

\setkeys{acs}{
  articletitle=true,
  maxauthors=0,
  etalmode=truncate
}

\title{Additive–Solvent Cross-Reactivity Alters Gas Evolution and Interphase Formation as Revealed by Electrochemical Reaction Networks}

\author{Jihye Park}
\affiliation{Materials Sciences Division, Lawrence Berkeley National Laboratory, Berkeley, California, 94720, United States}

\author{Handong Ling}
\affiliation{SES AI Corporation, Woburn, Massachusetts 01801, United States}

\author{Yinhe Wang}
\affiliation{Department of Materials Science and Engineering, University of California, Berkeley, Berkeley, California, 94720, United States}
\alsoaffiliation{Materials Sciences Division, Lawrence Berkeley National Laboratory, Berkeley, California, 94720, United States}

\author{Daniel Hannah}
\affiliation{SES AI Corporation, Woburn, Massachusetts 01801, United States}

\author{Kang Xu}
\affiliation{SES AI Corporation, Woburn, Massachusetts 01801, United States}
\alsoaffiliation{Department of Mechanical and Aerospace Engineering, The Ohio State University, Columbus, Ohio, 43210, United States}

\author{Kristin A. Persson}
\affiliation{Department of Materials Science and Engineering, University of California, Berkeley, Berkeley, California, 94720, United States}
\alsoaffiliation{Materials Sciences Division, Lawrence Berkeley National Laboratory, Berkeley, California, 94720, United States}
\email{kristinpersson@berkeley.edu}


\begin{document}

\begin{abstract}
Electrolyte additives can strongly alter electrolyte decomposition and solid--electrolyte interphase (SEI) formation, yet their cross-reactions with solvent-derived intermediates remain difficult to resolve from predefined mechanisms. Here, we extend the template-free electrochemical reaction network (eCRN) framework to explicitly incorporate 1,3,2-dioxathiolane-2,2-dioxide (DTD) as a reactive electrolyte component and compare predicted gas chemistry with gas chromatography measurements. The large-scale eCRN reveals previously unreported DTD-mediated pathways for gas and potential SEI product formation. An ethyl radical derived from reduced Li-coordinated ethyl methyl carbonate (LiEMC) serves as a branching point between \ce{C2H4} and \ce{C2H6} formation. The low-barrier hydrogen-transfer branch to \ce{C2H4} provides a mechanistic rationale for its increasing experimental predominance with DTD concentration. The network further identifies dehydrogenative C--O coupling between reduced LiEMC and ring-opened DTD${^-}$ as a mechanism for forming nonvolatile organosulfite adducts that may contribute to the SEI. This first eCRN study of electrolyte additive effects reveals how additive--solvent cross-reactions alter gas-forming chemistry and open new pathways for interphase formation.
\end{abstract}
Predicting complex interfacial reaction pathways and the surface chemistry they produce remains a central challenge in materials science. Electrochemical interfaces are particularly challenging because electron transfer introduces additional, potential-dependent reaction pathways, while the evolving interphase alters subsequent reactivity and transport. Lithium-ion batteries provide a technologically important example: their performance and long-term stability depend strongly on reactions at electrode--electrolyte interfaces. At the negative electrode, reductive decomposition of electrolyte components during initial cycling forms the solid--electrolyte interphase (SEI), which passivates the electrode surface while allowing \ce{Li+} transport.\cite{Peled1979} Its composition and stability influence continued electrolyte decomposition, interfacial resistance, gas evolution, and irreversible capacity loss.\cite{Madec2014DTD} Controlling this interfacial chemistry through electrolyte design is therefore central to improving battery performance and stability.\cite{Wan2024Interphase,Huang2024Electrolyte}

Functional additives provide a particularly effective means of modifying electrolyte decomposition because they can preferentially react at electrode interfaces and alter the resulting SEI chemistry.\cite{Klein2021,FTMS2023} 1,3,2-Dioxathiolane-2,2-dioxide (DTD, ethylene sulfate) is a well-established additive that is preferentially reduced at graphite anodes and contributes both inorganic and organic sulfur-containing species to the SEI, including \ce{Li2SO3} and \ce{ROSO2Li}.\cite{Madec2014DTD,Ding2016DTD,Jankowski2018Sulfur,Li2014DTD} Beyond its established role in SEI formation, DTD also modifies gas evolution. Measurements in NMC/graphite pouch cells showed that increasing the DTD concentration to 2--4 wt\% increased the evolved-gas volume, with gas chromatography (GC) identifying \ce{C2H4} as the dominant gaseous product.\cite{Hall2017DTD} Such gas evolution is undesirable because gas accumulation can cause cell swelling and pressure buildup while adversely affecting interfacial resistance and cell safety.\cite{Zheng2024Gas,Schomburg2024Formation} These observations indicate that the effects of DTD extend beyond interphase composition and motivate examining whether DTD-derived intermediates directly participate in and alter solvent-decomposition pathways.

Most mechanistic descriptions of DTD nevertheless focus on its preferential reduction and a limited set of predefined decomposition or solvent-coupling reactions.\cite{Madec2014DTD,Ding2016DTD,Hall2017DTD} Hall and co-workers, for example, proposed seven reactions of reduced DTD species with ethylene carbonate (EC) or ethyl methyl carbonate (EMC) and evaluated their thermodynamics.\cite{Hall2017DTD} However, the broader cross-reaction space between additive- and solvent-derived intermediates remains largely unexplored. Electrochemical reaction networks (eCRNs) provide a systematic framework for exploring this complex landscape without specifying the dominant mechanisms in advance. Template-free reaction enumeration connects large molecular datasets through stoichiometrically valid reactions, while stochastic network exploration can identify candidate products and their possible formation pathways.\cite{Barter2023,SpotteSmith2023} Comparison with experiment can then be used to assess which network-predicted products are realized under electrochemical conditions.

Here, we extend the eCRN framework to explicitly incorporate DTD as a reactive electrolyte component in an EC/EMC--lithium hexafluorophosphate (\ce{LiPF6}) electrolyte and examine how additive-derived species alter solvent decomposition. A molecular dataset containing 52,076 structures was constructed, more than twice the size of that used in the most recent battery eCRN study.\cite{mona2026} After species filtering, 24,343 species were retained for template-free reaction enumeration. The enumerated reactions were subsequently screened, yielding more than 400 million possible reactions. We combined reaction-network exploration with GC measurements to connect network-predicted gas chemistry with experiment. Among the candidate pathways identified by the network, targeted transition-state calculations were used to determine kinetically accessible reactions underlying gas evolution and the formation of potential SEI components. This approach extends established solvent-decomposition chemistry to previously unexplored DTD--solvent cross-reactions, revealing how additive-derived species reshape the broader electrolyte-decomposition network.

\begin{figure*}[t]
\centering
\includegraphics[width=\textwidth]{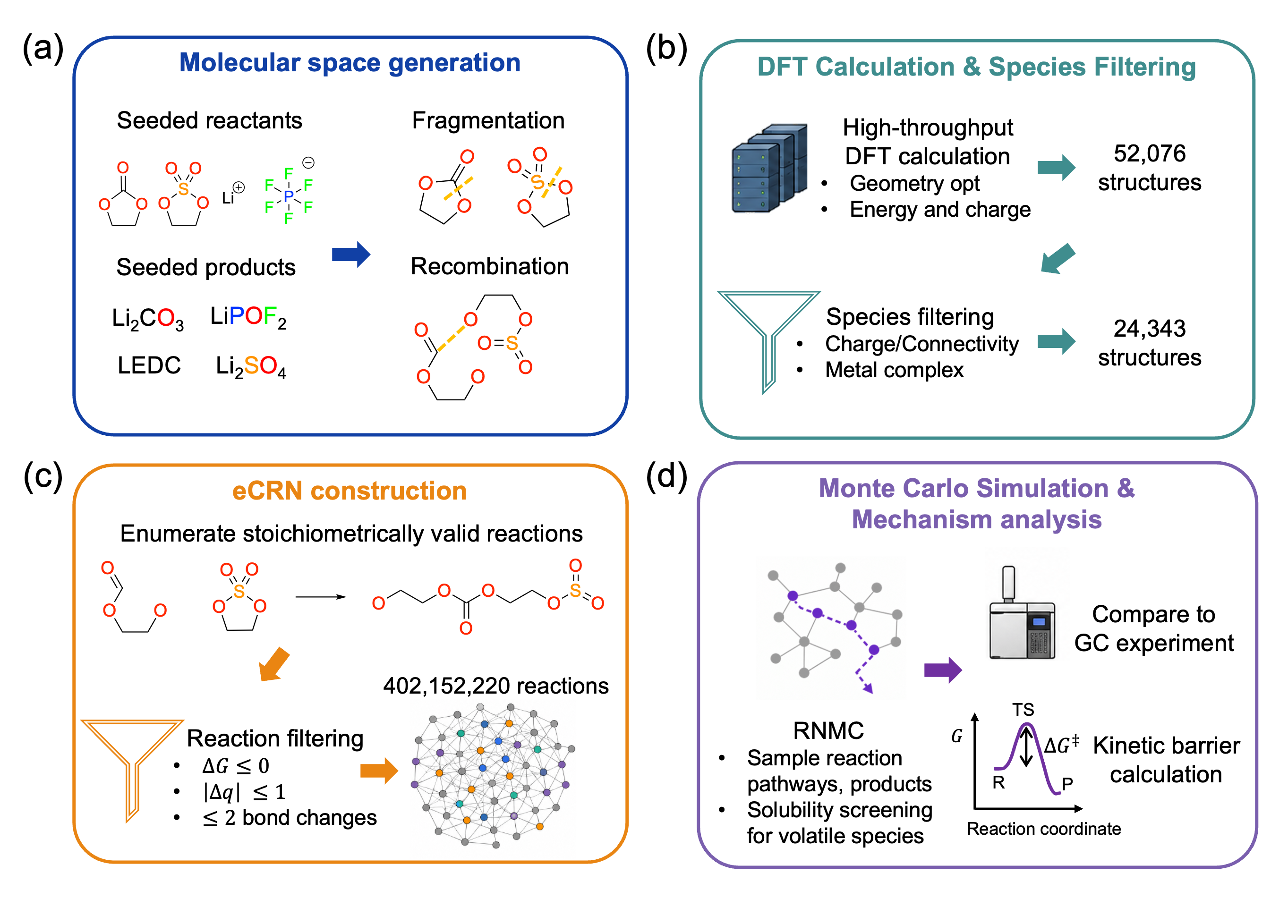}
\caption{Overview of the workflow for (a) molecular space generation, (b) high-throughput DFT calculations and species filtering, (c) eCRN construction, (d) Monte Carlo simulation followed by experimental and kinetic analysis.}
\label{fig:workflow}
\end{figure*}

The overall eCRN workflow is illustrated in Figure~\ref{fig:workflow}. We first generated molecular structures spanning the chemical space accessible from EC, EMC, \ce{LiPF6}, and DTD through molecular fragmentation and recombination. High-throughput DFT geometry optimizations and vibrational frequency calculations were then performed to obtain molecular energies and thermochemical corrections. The resulting dataset was subsequently augmented with structures from the previous battery eCRN study by Abdelgaid et al.\cite{mona2026}  The final dataset contained 52,076 structures, more than twice the size of the previous dataset. In particular, it includes 10,582 sulfur-containing structures derived from DTD chemistry, whereas the previous dataset contained no sulfur-containing structures. The expanded chemical space also extends toward larger and more highly charged species arising from additive--solvent recombination chemistry (Figure~S1). Species filtering was subsequently applied, leaving 24,343 species for reaction enumeration. Stoichiometrically allowed elementary reactions were then enumerated and screened to retain thermodynamically favorable reactions, yielding the final eCRN containing 402,152,220 possible reactions.

Using the constructed reaction network, we performed stochastic reaction network Monte Carlo (RNMC) simulations to identify candidate products and their reaction pathways without prescribing specific decomposition mechanisms. Each simulation was initialized with 30 \ce{Li+}, 30 \ce{PF6-}, 10 EC, 20 EMC, and 30 DTD species, with the EC/EMC ratio chosen to approximately reflect the 3:7 solvent mass ratio used experimentally. This composition was chosen to broadly sample both DTD-derived and solvent-derived chemistry rather than to quantitatively reproduce the experimental electrolyte composition. From the first 50,000 trajectories, 375 neutral, Li-free, closed-shell species were selected as an initial pool of potentially volatile species and evaluated by solubility calculations in EC/EMC. A generously estimated solubility below 6 M was used as a qualitative screening criterion for potentially volatile species, with gas concentrations and yields outside the scope of the screening. Subsequent consumption of these species was suppressed to approximate their removal by gas evolution. A second set of 50,000 RNMC trajectories was then performed on the modified network, from which 53 eCRN products were identified using product-selection criteria based on their formation-to-consumption ratio, final population, and pathway cost. Detailed procedures and numerical criteria for dataset preparation, eCRN construction, RNMC simulations, product identification, and solubility screening are provided in the computational methods section of Supporting Information.

\begin{figure*}[t]
\centering
\includegraphics[width=0.5\linewidth]{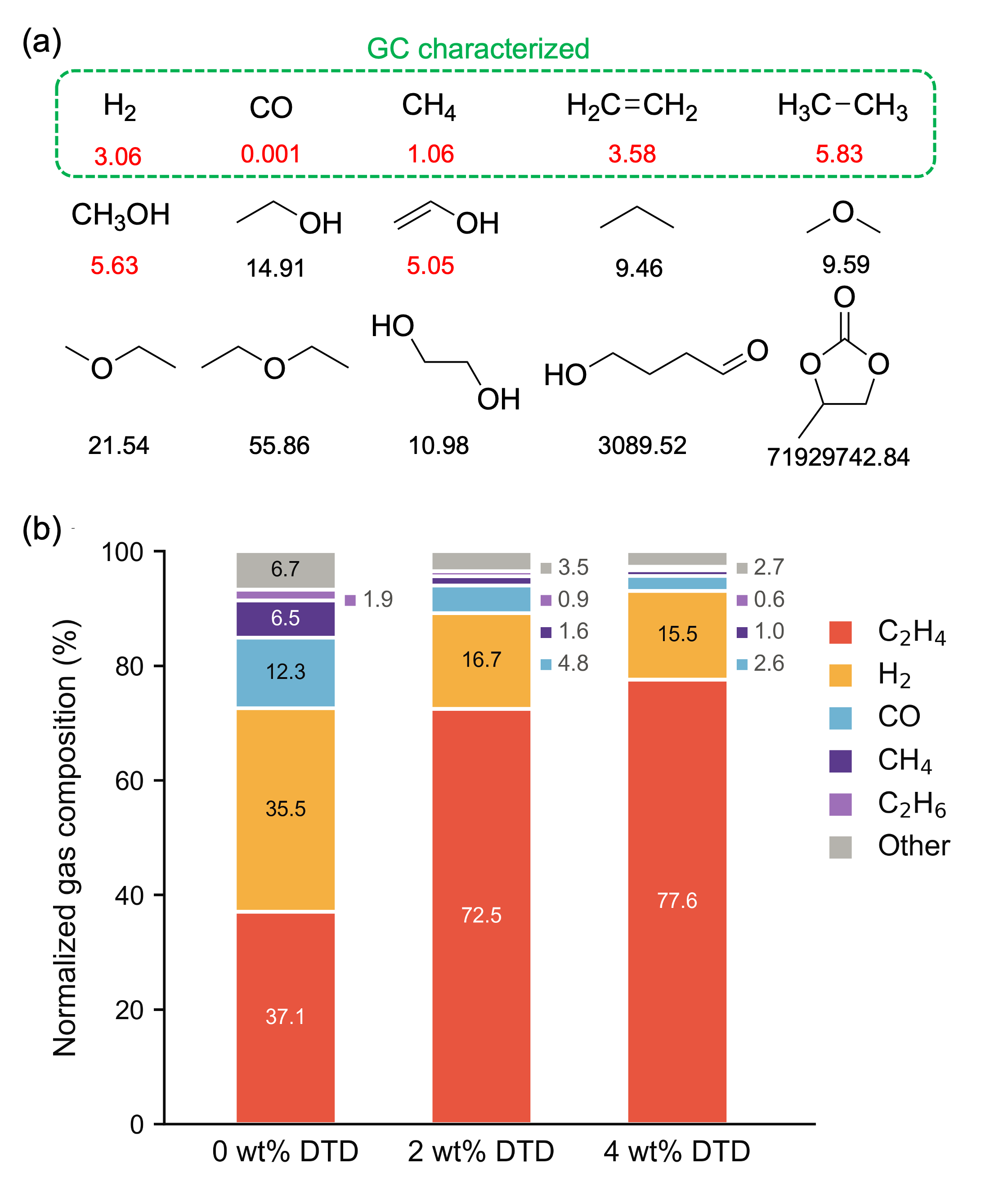}
\caption{(a) Neutral, Li-free eCRN products and their calculated solubility limits in EC/EMC (M). Volatile candidates with solubility limits below 6 M are highlighted in red, and experimentally detected gases are enclosed by the green dashed box. (b) Normalized gas composition measured by GC at DTD concentrations of 0, 2, and 4 wt\%. ``Other'' includes \ce{N2} and minor C$_3$/C$_4$ hydrocarbon species. }
\label{fig:gasnetwork}
\end{figure*}

Among the 53 eCRN products, 15 neutral, Li-free species were retained for volatile-product analysis (Figure~\ref{fig:gasnetwork}a); products excluded based on charge state or Li content are shown in Figure~S3. Solubility screening identified seven potentially volatile candidates: \ce{H2}, \ce{CH4}, \ce{C2H4}, \ce{C2H6}, \ce{CO}, \ce{CH3OH}, and \ce{CH2CHOH}. GC measurements of graphite/LFP pouch cells containing 0, 2, and 4 wt\% DTD in 1 M \ce{LiPF6} EC/EMC electrolyte detected the first five species at relative abundances above 0.1\%. Together, these species accounted for approximately 96.5--97.3\% of the detected gas composition in DTD-containing cells, indicating that the eCRN captured the major observed gas components (Figure~\ref{fig:gasnetwork}b). \ce{CH3OH} and \ce{CH2CHOH} were outside the analytical scope of the GC configuration. In comparison with the DTD-free baseline electrolyte, DTD addition was found to strongly shift the gas composition toward \ce{C2H4}, whose relative abundance increased from 37.1\% without DTD to 72.5\% and 77.6\% at 2 and 4 wt\% DTD, respectively. The \ce{C2H4}/\ce{C2H6} ratio increased by a factor of 6.6 between 0 and 4 wt\% DTD. Consistent with previous observations of increased \ce{C2H4} evolution upon DTD addition,\cite{Hall2017DTD} these results motivated examining how DTD-derived intermediates alter competing hydrocarbon-forming pathways.

To investigate this shift, selected low-cost, thermodynamically favorable pathways identified by the eCRN were refined using DFT transition-state calculations. These calculations characterize selected mechanisms rather than an exhaustive set of reactions or a quantitative kinetic model of gas evolution. A single representative mechanism was not assigned to \ce{H2} because the network contains numerous chemically similar and highly branched hydrogen-transfer routes, whereas more distinct reaction families could be identified for \ce{CH4}, \ce{C2H4}, \ce{C2H6}, \ce{CO}, \ce{CH3OH}, and \ce{CH2CHOH}. Activation free energies, \(\Delta G^{\ddagger}\), were evaluated relative to the corresponding isolated reactants and used to assess kinetic accessibility. A barrier of approximately 1 eV, corresponding to a reaction timescale of several hours at room temperature within transition-state theory, was used as a qualitative benchmark rather than a strict cutoff, while higher-barrier alternatives are discussed in the Supporting Information. 

Previous isotope-labeling measurements in DTD-free EC/EMC electrolytes assigned \ce{CH4} and \ce{C2H6} primarily to EMC-derived carbon and \ce{C2H4} and \ce{CO} predominantly to EC-derived chemistry.\cite{Leissing2021Gas} The refined eCRN pathways recover solvent-derived routes consistent with these assignments, including the conventional LiEC reduction and ring-opening route to \ce{C2H4} and an EC-derived route to \ce{CO}.\cite{SpotteSmith2022SEI} The network additionally identifies a DTD-mediated \ce{C2H4}-forming route from an EMC-derived ethyl radical and an EMC-derived pathway to \ce{CO}, extending the examined chemistry beyond these established routes.
\begin{figure*}[!t]
\centering
\includegraphics[width=\textwidth]{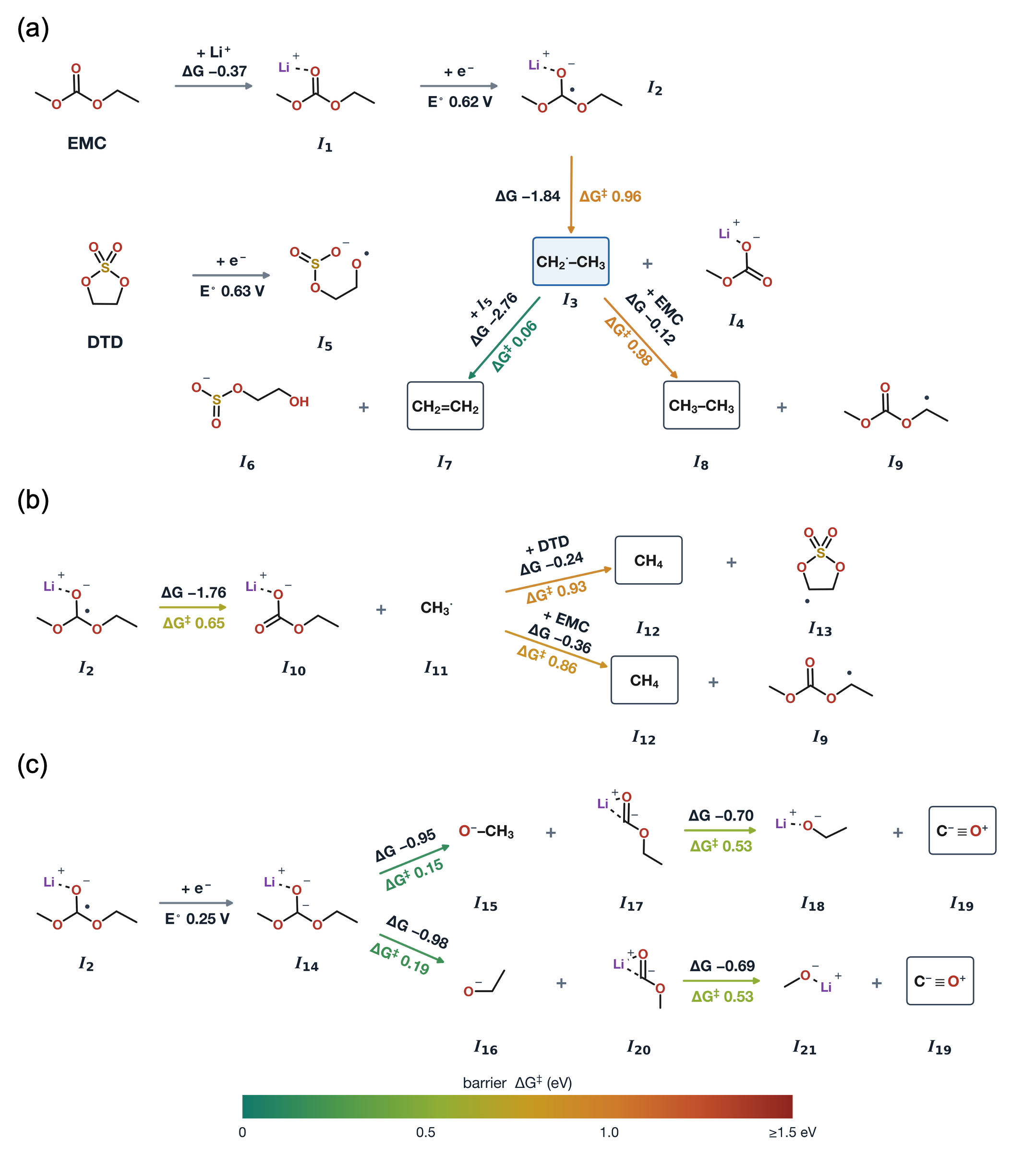}
\caption{DFT-refined reaction pathways for (a) competing \ce{C2H4} and \ce{C2H6} formation, (b) \ce{CH4} formation,  and (c) \ce{CO} formation. Reaction free energies (\(\Delta G\), eV), activation free energies (\(\Delta G^{\ddagger}\), eV), and reduction potentials (\(E^{\circ}\), V) are indicated. Arrow colors denote activation free-energy barriers. The ethyl-radical branching intermediate \(I_{3}\) is highlighted in blue.}
\label{fig:methaneethylene}
\end{figure*}

Importantly, we find that DTD directly affects the branching between \ce{C2H4} and \ce{C2H6} formation (Figure~\ref{fig:methaneethylene}a). Fragmentation of reduced LiEMC \(I_{2}\) produces lithium methyl carbonate \(I_{4}\) and an ethyl radical \(I_{3}\) with a barrier of 0.96 eV (\(I_{2}\rightarrow I_{3}+I_{4}\)). This ethyl radical serves as a common precursor to both gases. One-electron reduction of DTD is followed by barrierless ring opening to form the ring-opened DTD${^-}$  \(I_{5}\), consistent with previous calculations.\cite{Lee2024DTD} This intermediate accepts hydrogen from the ethyl radical \(I_{3}\), yielding the hydroxyalkyl sulfite \(I_{6}\) and \ce{C2H4} \(I_{7}\) with a barrier of only 0.06 eV (\(I_{3}+I_{5}\rightarrow I_{6}+I_{7}\)). In contrast, hydrogen abstraction by \(I_{3}\) from EMC produces \ce{C2H6} \(I_{8}\) and the dehydrogenated EMC \(I_{9}\) with a barrier of 0.98 eV (\(I_{3}+\mathrm{EMC}\rightarrow I_{8}+I_{9}\)). 

Other examined ethylene-forming routes include hydrogen transfer from an ethyl anion to EC with a barrier of 1.41 eV, and a DTD-derived sequence involving intramolecular hydrogen transfer followed by reduction and reaction with EMC, limited by an initial hydrogen-transfer barrier of 1.38 eV (Figure~S7, reactions S1--S5). For ethane, hydrogen abstraction by \(I_{3}\) from \(I_{5}\) yields \(I_{39}\) and \ce{C2H6} with a barrier of 1.04 eV (Figure~S8, reaction S6). Alternative ethane-forming reactions of methyl radicals with EMC or lithium ethyl carbonate have higher barriers of 1.90 and 2.57 eV, respectively (Figure~S8, reactions S7--S8). Among the pathways examined, the ethyl-radical branch provides the lowest-barrier routes to both gases, with a substantially lower kinetic barrier for ethylene formation.

The low-barrier hydrogen-transfer reaction between the ethyl radical \(I_{3}\) and ring-opened DTD${^-}$ \(I_{5}\) is mechanistically distinct from the DTD decomposition reaction proposed by Hall and co-workers, in which reduced \ce{Li2DTD} directly forms \ce{Li2SO4} and \ce{C2H4}.\cite{Hall2017DTD} Here, the ethylene carbon skeleton originates from the LiEMC-derived ethyl radical \(I_{3}\), while ring-opened DTD${^-}$ \(I_{5}\) acts as the hydrogen acceptor, providing an additional EMC-derived route alongside the conventional LiEC-derived pathway recovered by the network.\cite{SpotteSmith2022SEI} The low barrier of this cross-reaction relative to the examined ethane-forming branches provides a qualitative mechanistic rationale for the increased experimental \ce{C2H4}/\ce{C2H6} ratio upon DTD addition. 

For \ce{CH4}, fragmentation of reduced LiEMC \(I_{2}\) generates lithium ethyl carbonate \(I_{10}\) and a methyl radical \(I_{11}\) with a barrier of 0.65 eV (\(I_{2}\rightarrow I_{10}+I_{11}\), Figure~\ref{fig:methaneethylene}b). The methyl radical abstracts hydrogen from neutral DTD to form \ce{CH4} \(I_{12}\) and \(I_{13}\) with a barrier of 0.93 eV (\(I_{11}+\mathrm{DTD}\rightarrow I_{12}+I_{13}\)). Hydrogen abstraction from EMC has comparable barriers of 0.86 eV (\(I_{11}+\mathrm{EMC}\rightarrow I_{12}+I_{9}\)) and 0.94 eV (\(I_{11}+\mathrm{EMC}\rightarrow I_{12}+I_{45}\), Figure ~S9a, reaction S13). Neutral DTD therefore provides an additional hydrogen source, however without a clear kinetic advantage over EMC. Indeed, experimentally, the \ce{CH4} fraction did not increase upon DTD addition. This may partly reflect preferential reduction and barrierless ring opening of DTD to form \(I_{5}\),\cite{Lee2024DTD} redirecting DTD toward ethylene-forming and coupling reactions rather than hydrogen donation to methyl radicals.

For \ce{CO}, the recovered EC-derived pathway proceeds through ring opening and fragmentation of reduced dilithiated EC \(I_{42}\), with barriers of 0.01 and 0.13 eV, respectively (Figure ~S8b, reactions S9--S12). An additional EMC-derived route proceeds through further reduction of \(I_{2}\) to \(I_{14}\), followed by fragmentation to methoxide \(I_{15}\) and Li-coordinated ethyl carbonate \(I_{17}\), or ethoxide \(I_{16}\) and Li-coordinated methyl carbonate \(I_{20}\), with barriers of 0.15 and 0.19 eV, respectively (Figure~\ref{fig:methaneethylene}c). Subsequent decomposition of these carbonate intermediates releases \ce{CO} \(I_{19}\) and the corresponding lithium alkoxides---lithium ethoxide \(I_{18}\) or lithium methoxide \(I_{21}\)---with a barrier of 0.53 eV (\(I_{17}\rightarrow I_{18}+I_{19}\) and \(I_{20}\rightarrow I_{21}+I_{19}\)). Neither the EC- nor the EMC-derived pathway requires direct participation of DTD.

\begin{figure*}[!t]
\centering
\includegraphics[width=\textwidth]{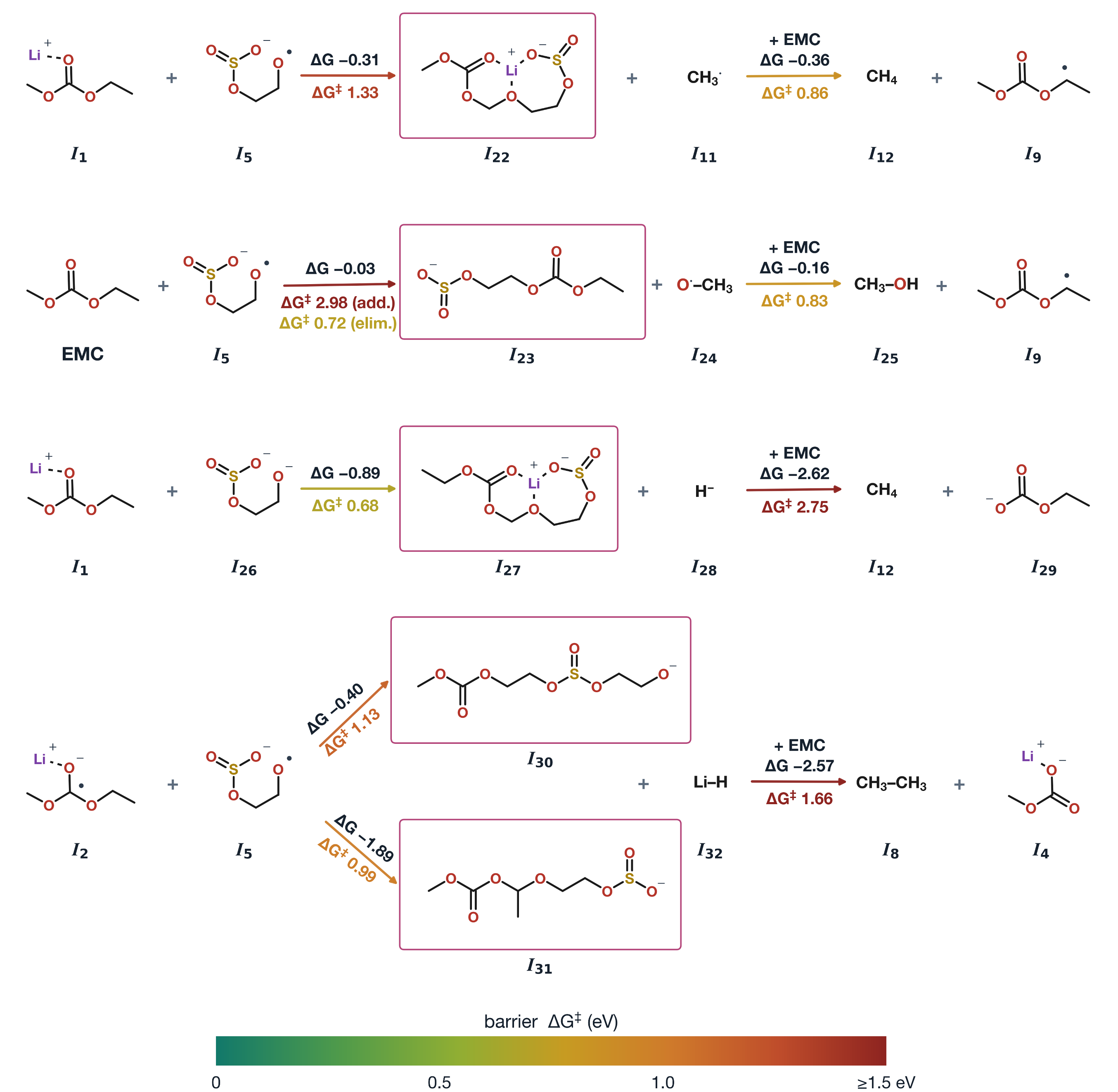}
\caption{DFT-refined DTD--solvent cross-reaction pathways involving C--O coupling accompanied by methyl, methoxy, hydride, or LiH elimination. Reaction free energies ($\Delta G$), activation free energies ($\Delta G^{\ddagger}$), and reduction potentials ($E^{\circ}$) are indicated. Arrow colors indicate the corresponding activation free-energy barriers. Nonvolatile DTD--solvent coupled products are highlighted with magenta boxes.}
\label{fig:dtdcoupling}
\end{figure*}

Among the predicted volatile products, \ce{CH3OH} formation is limited by the 2.98 eV entry barrier for \(I_{5}+\mathrm{EMC}\rightarrow I_{23}+I_{24}\) (Figure~\ref{fig:dtdcoupling}), whereas \ce{CH2CHOH} formation requires a precursor generated through intramolecular hydrogen transfer with a barrier of 1.38 eV (\(I_{35}\rightarrow I_{36}\), Figure ~S7, reaction S2). These precursor barriers suggest that neither species is likely to constitute a major gas product under the conditions examined here, although both were outside the analytical scope of the GC measurements.

The DTD--solvent cross-reactions associated with gas formation also generate nonvolatile adducts through C--O coupling accompanied by methyl, methoxy, hydride, or LiH elimination (Figure~\ref{fig:dtdcoupling}). LiEMC \(I_{1}\) reacts with ring-opened DTD\({^-}\) \(I_{5}\) through C--O bond formation and C--C bond cleavage to produce \(I_{22}\) and a methyl radical with a barrier of 1.33 eV (\(I_{1}+I_{5}\rightarrow I_{22}+I_{11}\)). The released methyl radical subsequently forms \ce{CH4} through hydrogen abstraction from EMC with a barrier of 0.86 eV (\(I_{11}+\mathrm{EMC}\rightarrow I_{12}+I_{9}\)), although access to this sequence is limited by the preceding coupling step. A related methoxy-elimination pathway forms \(I_{23}\) and \(I_{24}\) through an initial addition barrier of 2.98 eV, followed by a lower elimination barrier of 0.72 eV, limiting access to the associated \ce{CH3OH}-forming reactions.

By contrast, dehydrogenative C--O coupling proceeds through hydride or LiH elimination. LiEMC \(I_{1}\) reacts with \(I_{26}\), formed by further reduction of ring-opened DTD${^-}$ \(I_{5}\) (Figure~S9d, reaction S16), to produce the coupled product \(I_{27}\) and hydride \(I_{28}\) with a barrier of 0.68 eV (\(I_{1}+I_{26}\rightarrow I_{27}+I_{28}\)). Related LiH-elimination pathways between reduced LiEMC \(I_{2}\) and \(I_{5}\) yield \(I_{30}\) and \(I_{31}\) with barriers of 1.13 and 0.99 eV, respectively (\(I_{2}+I_{5}\rightarrow I_{30}+I_{32}\) and \(I_{2}+I_{5}\rightarrow I_{31}+I_{32}\)). Subsequent reactions of hydride and LiH with EMC to form \ce{CH4} and \ce{C2H6} have higher barriers of 2.75 and 1.66 eV, respectively (\(I_{28}+\mathrm{EMC}\rightarrow I_{12}+I_{29}\) and \(I_{32}+\mathrm{EMC}\rightarrow I_{8}+I_{4}\)). Thus, accessible coupling steps do not necessarily imply accessible downstream gas formation. These dehydrogenative pathways exhibit lower barriers than the methyl- and methoxy-elimination pathways examined here and represent a coupling mode distinct from the alkoxide-elimination chemistry previously proposed by Hall and co-workers.\cite{Hall2017DTD} They yield nonvolatile organosulfite adducts (\(I_{27}\), \(I_{30}\), and \(I_{31}\)) whose structural motifs are consistent with the \ce{ROSO2Li} species previously reported by XPS analysis of graphite electrodes in DTD-containing electrolytes, suggesting possible polyanion contributions to the SEI.\cite{Li2014DTD} These findings suggest that additive screening should consider cross-reactivity with solvent-derived intermediates in addition to preferential reduction. Ring-opened DTD\({^-}\) acts as a hydrogen acceptor in ethylene formation and as a coupling partner in nonvolatile adduct formation, illustrating how the same additive-derived intermediate participates in both gas-forming and potential interphase-forming chemistry. Assessing these competing hydrogen-transfer and coupling channels may help guide the design of additive--solvent combinations that limit gas formation while retaining accessible routes to nonvolatile interphase precursors.

In this work, we combined large-scale eCRN analysis, targeted kinetic calculations, and GC measurements to investigate how DTD modifies electrolyte decomposition in an EC/EMC-based lithium-ion battery electrolyte. To our knowledge, this is the first large-scale eCRN study to explicitly incorporate an electrolyte additive as a reactive component through template-free reaction enumeration. Starting from 52,076 molecular structures, including 10,582 sulfur-containing structures, we constructed a network comprising 24,343 species and more than 400 million possible reactions. This expanded reaction space enables systematic exploration of cross-reactions between additive- and solvent-derived intermediates without prescribing their mechanisms in advance.

The eCRN captured the major experimentally observed gas components and revealed distinct roles of DTD in their formation. GC measurements showed that the ethylene fraction increased from 37.1\% without DTD to 77.6\% at 4 wt\% DTD, accompanied by a 6.6-fold increase in the \ce{C2H4}/\ce{C2H6} ratio. Mechanistic analysis identified an EMC-derived ethyl radical as a branching intermediate: reaction with ring-opened DTD${^-}$ forms ethylene with a kinetic barrier of only 0.06 eV, whereas the examined ethane-forming branches have higher barriers of 0.98 and 1.04 eV. This cross-reaction provides a qualitative mechanistic rationale for the observed shift toward ethylene. For \ce{CH4}, neutral DTD can serve as a hydrogen donor, but hydrogen abstraction from DTD and EMC has comparable barriers, providing no clear kinetic advantage for the DTD-mediated route. Similarly, the identified CO-forming pathways proceed through EC- and EMC-derived intermediates without direct participation of DTD. Experimentally, neither the \ce{CH4} nor the \ce{CO} fraction increased upon DTD addition. Together, these results highlight the distinct roles of DTD in gas-forming chemistry. 

Beyond gas formation, DTD--solvent cross-reactions reveal dehydrogenative C--O coupling between reduced LiEMC and ring-opened DTD${^-}$ through hydride or LiH elimination. These pathways exhibit lower barriers than the methyl- and methoxy-elimination pathways examined here and generate nonvolatile organosulfite adducts that may contribute to the SEI. The same additive-derived intermediate can therefore participate in both ethylene formation and potential interphase-forming chemistry. Combining template-free network exploration with targeted kinetic analysis and experiment provides a framework for resolving these distinct reaction channels and understanding how additive--solvent cross-reactivity redirects electrolyte decomposition.

\section{Associated Content}

\subsection{Supporting Information}
The Supporting Information includes detailed computational and experimental methods; characteristics of the molecular dataset and comparison with a previous battery eCRN dataset; calculated reduction potentials of LiDTD, LiEC, and LiEMC; averaged RNMC trajectories and eCRN products excluded from volatile-product screening; TCD and FID chromatograms for the 0, 2, and 4 wt\% DTD cells; and additional DFT-refined reaction mechanisms for \ce{CH4}, \ce{C2H6}, \ce{C2H4}, \ce{CH3OH}, and \ce{CH2CHOH} formation.

\subsection{Data Availability Statement}
The computational data generated in this study will be publicly available in a Figshare repository upon publication. Two JavaScript Object Notation (JSON) files are included in the repository. \texttt{cholifps.json} contains the structural, electronic, bonding, vibrational, and thermochemical properties of the 52,076 molecular structures used to construct the electrochemical reaction network. \texttt{reaction\_pathways.json} contains structural data for the reactants, intermediates, products, and transition states associated with the reaction pathways discussed in this work, labeled according to Figures~3--4 and Figures ~S7--S9.

\section{Author Information}

\subsection{Corresponding Author}
Kristin A. Persson --- Department of Materials Science and Engineering, University of California, Berkeley, Berkeley, California 94720, United States; Materials Sciences Division, Lawrence Berkeley National Laboratory, Berkeley, California 94720, United States; orcid.org/0000-0003-2495-5509; kristinpersson@berkeley.edu

\subsection{Authors}

{\setlength{\parindent}{0pt}

Jihye Park --- Materials Sciences Division, Lawrence Berkeley National Laboratory, Berkeley, California 94720, United States; orcid.org/0000-0002-4704-5201

Handong Ling --- SES AI Corporation, Woburn, Massachusetts 01801, United States

Yinhe Wang --- Department of Materials Science and Engineering, University of California, Berkeley, Berkeley, California 94720, United States; Materials Sciences Division, Lawrence Berkeley National Laboratory, Berkeley, California 94720, United States

Daniel Hannah --- SES AI Corporation, Woburn, Massachusetts 01801, United States

Kang Xu --- SES AI Corporation, Woburn, Massachusetts 01801, United States;
Department of Mechanical and Aerospace Engineering, The Ohio State University, Columbus, Ohio, 43210, United States
}

\subsection{Author Contributions}
J.P., H.L., Y.W., D.H., K.X., and K.A.P. contributed to the conception and planning of the study. J.P., H.L., and Y.W. performed the high-throughput DFT calculations and contributed to dataset generation. J.P. performed the reaction-network and targeted kinetic barrier calculations, analyzed the data, and wrote the initial manuscript. H.L., Y.W., D.H., and K.X. contributed to data analysis and interpretation. K.A.P. supervised the project and contributed to the interpretation of the results and revision of the manuscript. All authors reviewed and approved the final manuscript.

\subsection{Notes}
The authors declare no competing financial interest.  

\section{Acknowledgments}
This work was supported by SES AI through the project “Extension of Chemical Reaction Networks to the Prediction of SEI Composition for Novel Electrolyte Systems.” Algorithmic development for transition state calculations was supported by the Battery Materials Research program under the Assistant Secretary for Critical Materials and Energy Innovation (CMEI), Transportation Technologies Office of the U.S. Department of Energy, Contract DE-AC0205CH11231. Additionally, a portion of the research was performed using computational resources sponsored by the Department of Energy’s Office of Energy Efficiency and Renewable Energy and located at the National Laboratory of the Rockies.

\bibliography{references}

@article{Hall2017DTD,
  author  = {Hall, David S. and Allen, J. P. and Glazier, Stephen L. and Ellis, L. D. and Ma, Lin and Peters, Jeremy M. and Hill, I. G. and Dahn, J. R.},
  title   = {The Solid-Electrolyte Interphase Formation Reactions of Ethylene Sulfate and Its Synergistic Chemistry with Prop-1-ene-1,3-Sultone in Lithium-Ion Cells},
  journal = {Journal of The Electrochemical Society},
  year    = {2017},
  volume  = {164},
  number  = {14},
  pages   = {A3445--A3453},
  doi     = {10.1149/2.0181714jes}
}

@article{Xia2016EMC,
  author  = {Xia, Jian and Petibon, Remi and Xiong, Deijun and Ma, Lin and Dahn, J. R.},
  title   = {Enabling Linear Alkyl Carbonate Electrolytes for High Voltage Li-Ion Cells},
  journal = {Journal of Power Sources},
  year    = {2016},
  volume  = {328},
  pages   = {124--135},
  doi     = {10.1016/j.jpowsour.2016.08.015}
}

@article{Peled1979,
  author  = {Peled, Emanuel},
  title   = {The Electrochemical Behavior of Alkali and Alkaline Earth Metals in Nonaqueous Battery Systems---The Solid Electrolyte Interphase Model},
  journal = {Journal of The Electrochemical Society},
  year    = {1979},
  volume  = {126},
  number  = {12},
  pages   = {2047--2051},
  doi     = {10.1149/1.2128859}
}

@article{Madec2014DTD,
  author  = {Madec, L{\'e}na{\"i}c and Xia, Jian and Petibon, R{\'e}mi and Nelson, Kathlyne J. and Sun, Jon-Paul and Hill, Ian G. and Dahn, Jeff R.},
  title   = {Effect of Sulfate Electrolyte Additives on LiNi1/3Mn1/3Co1/3O2/Graphite Pouch Cell Lifetime: Correlation between XPS Surface Studies and Electrochemical Test Results},
  journal = {The Journal of Physical Chemistry C},
  year    = {2014},
  volume  = {118},
  number  = {51},
  pages   = {29608--29622},
  doi     = {10.1021/jp509731y}
}

@article{Lee2024DTD,
  author  = {Lee, Jaeho and Shin, Kyoung-Hee and Han, Young-Kyu},
  title   = {Unveiling the molecular mechanism of 1,3,2-dioxathiolane 2,2-dioxide in a propylene carbonate-based battery electrolyte},
  journal = {Journal of Molecular Liquids},
  year    = {2024},
  volume  = {395},
  pages   = {123817},
  doi     = {10.1016/j.molliq.2023.123817}
}

@article{SpotteSmith2023,
  author = {Spotte-Smith, Evan Walter Clark and Blau, Samuel M. and Barter, Daniel and Leon, Nathan J. and Hahn, Nathan T. and Redkar, Nikita S. and Zavadil, Kevin R. and Liao, Chen and Persson, Kristin A.},
  title = {Chemical Reaction Networks Explain Gas Evolution Mechanisms in Mg-Ion Batteries},
  journal = {J. Am. Chem. Soc.},
  year = {2023},
  volume = {145},
  number = {22},
  pages = {12181--12192},
  doi = {10.1021/jacs.3c02222}
}

@article{Barter2023,
  author = {Barter, Daniel and Spotte-Smith, Evan Walter Clark and Redkar, Nikita S. and Khanwale, Aniruddh and Dwaraknath, Shyam and Persson, Kristin A. and Blau, Samuel M.},
  title = {Predictive Stochastic Analysis of Massive Filter-Based Electrochemical Reaction Networks},
  journal = {Digital Discovery},
  year = {2023},
  volume = {2},
  pages = {123--137},
  doi = {10.1039/D2DD00117A}
}

@article{SpotteSmith2021,
  author = {Spotte-Smith, Evan Walter Clark and Blau, Samuel M. and Xie, Xiaowei and Patel, Hetal D. and Wen, Mingjian and Wood, Brandon and Dwaraknath, Shyam and Persson, Kristin A.},
  title = {Quantum Chemical Calculations of Lithium-Ion Battery Electrolyte and Interphase Species},
  journal = {Sci. Data},
  year = {2021},
  volume = {8},
  pages = {203},
  doi = {10.1038/s41597-021-00986-9}
}

@article{Zichi2024,
  author = {Zichi, Laura and Barter, Daniel and Sivonxay, Eric and Spotte-Smith, Evan Walter Clark and Mohanakrishnan, Rohith Srinivaas and Chan, Emory M. and Persson, Kristin Aslaug and Blau, Samuel M.},
  title = {{RNMC}: Kinetic Monte Carlo Implementations for Complex Reaction Networks},
  journal = {J. Open Source Softw.},
  year = {2024},
  volume = {9},
  number = {104},
  pages = {7244},
  doi = {10.21105/joss.07244}
}

@article{Gillespie1977,
  author = {Gillespie, Daniel T.},
  title = {Exact Stochastic Simulation of Coupled Chemical Reactions},
  journal = {J. Phys. Chem.},
  year = {1977},
  volume = {81},
  number = {25},
  pages = {2340--2361},
  doi = {10.1021/j100540a008}
}

@article{Mardirossian2014,
  author = {Mardirossian, Narbe and Head-Gordon, Martin},
  title = {{$\omega$B97X-V}: A 10-Parameter, Range-Separated Hybrid, Generalized Gradient Approximation Density Functional with Nonlocal Correlation, Designed by a Survival-of-the-Fittest Strategy},
  journal = {Phys. Chem. Chem. Phys.},
  year = {2014},
  volume = {16},
  pages = {9904--9924},
  doi = {10.1039/C4CP02010A}
}

@article{Ong2013,
  author = {Ong, Shyue Ping and Richards, William Davidson and Jain, Anubhav and Hautier, Geoffroy and Kocher, Michael and Cholia, Shreyas and Gunter, Dan and Chevrier, Vincent L. and Persson, Kristin A. and Ceder, Gerbrand},
  title = {Python Materials Genomics ({pymatgen}): A Robust, Open-Source Python Library for Materials Analysis},
  journal = {Comput. Mater. Sci.},
  year = {2013},
  volume = {68},
  pages = {314--319},
  doi = {10.1016/j.commatsci.2012.10.028}
}

@article{mona2026,
author = {Abdelgaid, Mona and Hvidsten, Oliver and Sombret, Th{\'e}o and Kherchiche, Egon and Maillard, Julien and Gajan, Antonin and Bernard, Patrick and Kaźmierczak, Kamila and Araya-Polo, Mauricio and Salvato Vallverdu, Germain and Afonso, Carlos and Giusti, Pierre and Persson, Kristin A.},
title = {Identification of Solid-Electrolyte Interphase Species by Joint Characterization of Li-Ion Battery Chemistry by Mass Spectrometry and Electrochemical Reaction Networks},
journal = {Journal of the American Chemical Society},
volume = {148},
number = {16},
pages = {17493-17507},
year = {2026},
doi = {10.1021/jacs.6c04755},
    note ={PMID: 41980899},

}

@article{pyscf2020,
    author = {Sun, Qiming and Zhang, Xing and Banerjee, Samragni and Bao, Peng and Barbry, Marc and Blunt, Nick S. and Bogdanov, Nikolay A. and Booth, George H. and Chen, Jia and Cui, Zhi-Hao and Eriksen, Janus J. and Gao, Yang and Guo, Sheng and Hermann, Jan and Hermes, Matthew R. and Koh, Kevin and Koval, Peter and Lehtola, Susi and Li, Zhendong and Liu, Junzi and Mardirossian, Narbe and McClain, James D. and Motta, Mario and Mussard, Bastien and Pham, Hung Q. and Pulkin, Artem and Purwanto, Wirawan and Robinson, Paul J. and Ronca, Enrico and Sayfutyarova, Elvira R. and Scheurer, Maximilian and Schurkus, Henry F. and Smith, James E. T. and Sun, Chong and Sun, Shi-Ning and Upadhyay, Shiv and Wagner, Lucas K. and Wang, Xiao and White, Alec and Whitfield, James Daniel and Williamson, Mark J. and Wouters, Sebastian and Yang, Jun and Yu, Jason M. and Zhu, Tianyu and Berkelbach, Timothy C. and Sharma, Sandeep and Sokolov, Alexander Yu. and Chan, Garnet Kin-Lic},
    title = {Recent developments in the PySCF program package},
    journal = {The Journal of Chemical Physics},
    volume = {153},
    number = {2},
    pages = {024109},
    year = {2020},
    month = {07},
    issn = {0021-9606},
    doi = {10.1063/5.0006074},
    url = {https://doi.org/10.1063/5.0006074},
    eprint = {https://pubs.aip.org/aip/jcp/article-pdf/doi/10.1063/5.0006074/16722275/024109_1_online.pdf},
}

@article{Shao17012015,
author = {Yihan Shao and Zhengting Gan and Evgeny Epifanovsky and Andrew T.B. Gilbert and Michael Wormit and Joerg Kussmann and Adrian W. Lange and Andrew Behn and Jia Deng and Xintian Feng and Debashree Ghosh and Matthew Goldey and Paul R. Horn and Leif D. Jacobson and Ilya Kaliman and Rustam Z. Khaliullin and Tomasz Kuś and Arie Landau and Jie Liu and Emil I. Proynov and Young Min Rhee and Ryan M. Richard and Mary A. Rohrdanz and Ryan P. Steele and Eric J. Sundstrom and H. Lee Woodcock III and Paul M. Zimmerman and Dmitry Zuev and Ben Albrecht and Ethan Alguire and Brian Austin and Gregory J. O. Beran and Yves A. Bernard and Eric Berquist and Kai Brandhorst and Ksenia B. Bravaya and Shawn T. Brown and David Casanova and Chun-Min Chang and Yunqing Chen and Siu Hung Chien and Kristina D. Closser and Deborah L. Crittenden and Michael Diedenhofen and Robert A. DiStasio Jr. and Hainam Do and Anthony D. Dutoi and Richard G. Edgar and Shervin Fatehi and Laszlo Fusti-Molnar and An Ghysels and Anna Golubeva-Zadorozhnaya and Joseph Gomes and Magnus W.D. Hanson-Heine and Philipp H.P. Harbach and Andreas W. Hauser and Edward G. Hohenstein and Zachary C. Holden and Thomas-C. Jagau and Hyunjun Ji and Benjamin Kaduk and Kirill Khistyaev and Jaehoon Kim and Jihan Kim and Rollin A. King and Phil Klunzinger and Dmytro Kosenkov and Tim Kowalczyk and Caroline M. Krauter and Ka Un Lao and Adèle D. Laurent and Keith V. Lawler and Sergey V. Levchenko and Ching Yeh Lin and Fenglai Liu and Ester Livshits and Rohini C. Lochan and Arne Luenser and Prashant Manohar and Samuel F. Manzer and Shan-Ping Mao and Narbe Mardirossian and Aleksandr V. Marenich and Simon A. Maurer and Nicholas J. Mayhall and Eric Neuscamman and C. Melania Oana and Roberto Olivares-Amaya and Darragh P. O’Neill and John A. Parkhill and Trilisa M. Perrine and Roberto Peverati and Alexander Prociuk and Dirk R. Rehn and Edina Rosta and Nicholas J. Russ and Shaama M. Sharada and Sandeep Sharma and David W. Small and Alexander Sodt and Tamar Stein and David Stück and Yu-Chuan Su and Alex J.W. Thom and Takashi Tsuchimochi and Vitalii Vanovschi and Leslie Vogt and Oleg Vydrov and Tao Wang and Mark A. Watson and Jan Wenzel and Alec White and Christopher F. Williams and Jun Yang and Sina Yeganeh and Shane R. Yost and Zhi-Qiang You and Igor Ying Zhang and Xing Zhang and Yan Zhao and Bernard R. Brooks and Garnet K.L. Chan and Daniel M. Chipman and Christopher J. Cramer and William A. Goddard III and Mark S. Gordon and Warren J. Hehre and Andreas Klamt and Henry F. Schaefer III and Michael W. Schmidt and C. David Sherrill and Donald G. Truhlar and Arieh Warshel and Xin Xu and Alán Aspuru-Guzik and Roi Baer and Alexis T. Bell and Nicholas A. Besley and Jeng-Da Chai and Andreas Dreuw and Barry D. Dunietz and Thomas R. Furlani and Steven R. Gwaltney and Chao-Ping Hsu and Yousung Jung and Jing Kong and Daniel S. Lambrecht and WanZhen Liang and Christian Ochsenfeld and Vitaly A. Rassolov and Lyudmila V. Slipchenko and Joseph E. Subotnik and Troy Van Voorhis and John M. Herbert and Anna I. Krylov and Peter M.W. Gill and Martin Head-Gordon},
title = {Advances in molecular quantum chemistry contained in the Q-Chem 4 program package},
journal = {Molecular Physics},
volume = {113},
number = {2},
pages = {184--215},
year = {2015},
publisher = {Taylor \& Francis},
doi = {10.1080/00268976.2014.952696},


URL = { 
    
        https://doi.org/10.1080/00268976.2014.952696
    
    

},
eprint = { 
    
        https://doi.org/10.1080/00268976.2014.952696
    
    

}

}

@Article{C3CP54374A,
author ="Mardirossian, Narbe and Head-Gordon, Martin",
title  ="{$\omega$}B97X-V: A 10-parameter{,} range-separated hybrid{,} generalized gradient approximation density functional with nonlocal correlation{,} designed by a survival-of-the-fittest strategy",
journal  ="Phys. Chem. Chem. Phys.",
year  ="2014",
volume  ="16",
issue  ="21",
pages  ="9904-9924",
publisher  ="The Royal Society of Chemistry",
doi  ="10.1039/C3CP54374A",
url  ="http://dx.doi.org/10.1039/C3CP54374A",
}

@Article{B508541A,
author ="Weigend, Florian and Ahlrichs, Reinhart",
title  ="Balanced basis sets of split valence{,} triple zeta valence and quadruple zeta valence quality for H to Rn: Design and assessment of accuracy",
journal  ="Phys. Chem. Chem. Phys.",
year  ="2005",
volume  ="7",
issue  ="18",
pages  ="3297-3305",
publisher  ="The Royal Society of Chemistry",
doi  ="10.1039/B508541A",
url  ="http://dx.doi.org/10.1039/B508541A"}

@article{smd2009,
author = {Marenich, Aleksandr V. and Cramer, Christopher J. and Truhlar, Donald G.},
title = {Universal Solvation Model Based on Solute Electron Density and on a Continuum Model of the Solvent Defined by the Bulk Dielectric Constant and Atomic Surface Tensions},
journal = {The Journal of Physical Chemistry B},
volume = {113},
number = {18},
pages = {6378-6396},
year = {2009},
doi = {10.1021/jp810292n},
    note ={PMID: 19366259},

URL = { 
    
        https://doi.org/10.1021/jp810292n
    
    

},
eprint = { 
    
        https://doi.org/10.1021/jp810292n
    
    

}

}

@Article{egusphere-2025-2564,
AUTHOR = {Bezaatpour, M. and Dal Maso, M. and Rissanen, M.},
TITLE = {VaPOrS v1.0.1: An automated model for estimating vapor pressure of organic compounds using SMILES notation},
JOURNAL = {EGUsphere},
VOLUME = {2025},
YEAR = {2025},
PAGES = {1--47},
URL = {https://egusphere.copernicus.org/preprints/2025/egusphere-2025-2564/},
DOI = {10.5194/egusphere-2025-2564}
}

@article{Klein2021,
  author  = {Klein, Sven and Harte, Patrick and van Wickeren, Stefan and Borzutzki, Kristina and R{\"o}ser, Stephan and B{\"a}rmann, Philipp and Nowak, Sascha and Winter, Martin and Placke, Tobias and Kasnatscheew, Johannes},
  title   = {Re-evaluating Common Electrolyte Additives for High-Voltage Lithium Ion Batteries},
  journal = {Cell Reports Physical Science},
  year    = {2021},
  volume  = {2},
  number  = {8},
  pages   = {100521},
  doi     = {10.1016/j.xcrp.2021.100521}
}

@article{FTMS2023,
  author  = {Chen, Qiurong and Chen, Min and Xie, Zhangyating and Zhou, Kuan and Chen, Tianwei and Luo, Shen and Chen, Shuai and Li, Rongdong and Li, Xiaoqing and Xu, Mengqing and Li, Weishan},
  title   = {Constructing a Highly Robust Interface Film for Enhancing Rate Performance of Graphite Anode via a Novel Electrolyte Additive},
  journal = {The Journal of Physical Chemistry Letters},
  year    = {2023},
  volume  = {14},
  number  = {49},
  pages   = {10863--10869},
  doi     = {10.1021/acs.jpclett.3c02714}
}

@article{Jankowski2018Sulfur,
  author  = {Jankowski, Piotr and Lindahl, Niklas and Weidow, Jonathan and Wieczorek, W{\l}adys{\l}aw and Johansson, Patrik},
  title   = {Impact of Sulfur-Containing Additives on Lithium-Ion Battery Performance: From Computational Predictions to Full-Cell Assessments},
  journal = {ACS Applied Energy Materials},
  year    = {2018},
  volume  = {1},
  number  = {6},
  pages   = {2582--2591},
  doi     = {10.1021/acsaem.8b00295}
}

@article{Ding2016DTD,
  author  = {Ding, Zhiying and Li, Xuecheng and Wei, Tingru and Yin, Zhoulan and Li, Xinhai},
  title   = {Improved Compatibility of Graphite Anode for Lithium Ion Battery Using Sulfuric Esters},
  journal = {Electrochimica Acta},
  year    = {2016},
  volume  = {196},
  pages   = {622--628},
  doi     = {10.1016/j.electacta.2016.02.205}
}

@article{Li2014DTD,
  author  = {Li, Xuecheng and Yin, Zhoulan and Li, Xinhai and Wang, Chao},
  title   = {Ethylene sulfate as film formation additive to improve the compatibility of graphite electrode for lithium-ion battery},
  journal = {Ionics},
  year    = {2014},
  volume  = {20},
  pages   = {795--801},
  doi     = {10.1007/s11581-013-1036-5}
}

@article{Wan2024Interphase,
  author  = {Wan, Hongli and Xu, Jijian and Wang, Chunsheng},
  title   = {Designing Electrolytes and Interphases for High-Energy Lithium Batteries},
  journal = {Nature Reviews Chemistry},
  year    = {2024},
  volume  = {8},
  number  = {1},
  pages   = {30--44},
  doi     = {10.1038/s41570-023-00557-z}
}

@article{Huang2024Electrolyte,
  author  = {Huang, Zhenxin and Xiao, Zichun and Jin, Ruoshan and Li, Zhen and Shu, Chengyong and Shi, Renyi and Wang, Xiaowei and Tang, Zexun and Tang, Wei and Wu, Yuping},
  title   = {A Comprehensive Review on Liquid Electrolyte Design for Low-Temperature Lithium/Sodium Metal Batteries},
  journal = {Energy \& Environmental Science},
  year    = {2024},
  volume  = {17},
  number  = {15},
  pages   = {5365--5386},
  doi     = {10.1039/D4EE02060J}
}

@article{Glendening2013NBO,
  author  = {Glendening, Eric D. and Landis, Clark R. and Weinhold, Frank},
  title   = {NBO 6.0: Natural Bond Orbital Analysis Program},
  journal = {Journal of Computational Chemistry},
  year    = {2013},
  volume  = {34},
  number  = {16},
  pages   = {1429--1437},
  doi     = {10.1002/jcc.23266}
}

@misc{pygsm_reference,
  author       = {Aldaz, Cody},
  title        = {pyGSM: Python Implementation of the Growing String Method},
  year         = {2020},
  howpublished = {\url{https://github.com/ZimmermanGroup/pyGSM}},
  note         = {Accessed 2026-08-24}
}

@article{SpotteSmith2022SEI,
  author  = {Spotte-Smith, Evan Walter Clark and Kam, Ronald L. and Barter, Daniel and Xie, Xiaowei and Hou, Tingzheng and Dwaraknath, Shyam and Blau, Samuel M. and Persson, Kristin A.},
  title   = {Toward a Mechanistic Model of Solid--Electrolyte Interphase Formation and Evolution in Lithium-Ion Batteries},
  journal = {ACS Energy Letters},
  year    = {2022},
  volume  = {7},
  number  = {4},
  pages   = {1446--1453},
  doi     = {10.1021/acsenergylett.2c00517}
}

@article{Leissing2021Gas,
  author  = {Lei{\ss}ing, Marco and Peschel, Christoph and Horsthemke, Fabian and Wiemers-Meyer, Simon and Winter, Martin and Nowak, Sascha},
  title   = {The Origin of Gaseous Decomposition Products Formed During SEI Formation Analyzed by Isotope Labeling in Lithium-Ion Battery Electrolytes},
  journal = {Batteries \& Supercaps},
  year    = {2021},
  volume  = {4},
  number  = {11},
  pages   = {1731--1738},
  doi     = {10.1002/batt.202100208}
}

@article{Zheng2024Gas,
  author  = {Zheng, Tianye and Muneeswara, Madithedu and Miao, Yinping and Huang, Jiaqiang and Zhang, Leiting and Hall, David S. and Boles, Steven T. and Jin, Wei},
  title   = {Gas Evolution in Li-Ion Rechargeable Batteries: A Review on Operando Sensing Technologies, Gassing Mechanisms, and Emerging Trends},
  journal = {ChemElectroChem},
  year    = {2024},
  volume  = {11},
  number  = {15},
  pages   = {e202400065},
  doi     = {10.1002/celc.202400065}
}

@article{Schomburg2024Formation,
  author  = {Schomburg, Felix and Heidrich, Bastian and Wennemar, Sarah and Drees, Robin and Roth, Thomas and Kurrat, Michael and Heimes, Heiner and Jossen, Andreas and Winter, Martin and Cheong, Jun Young and R{\"o}der, Fridolin},
  title   = {Lithium-Ion Battery Cell Formation: Status and Future Directions towards a Knowledge-Based Process Design},
  journal = {Energy \& Environmental Science},
  year    = {2024},
  volume  = {17},
  pages   = {2686--2733},
  doi     = {10.1039/D3EE03559J}
}

\end{document}


\renewcommand{\thefigure}{S\arabic{figure}}
\renewcommand{\thetable}{S\arabic{table}}
\renewcommand{\theequation}{S\arabic{equation}}
\renewcommand{\thepage}{S\arabic{page}}

\clearpage
\setcounter{tocdepth}{2}
\tableofcontents
\clearpage

\section{Methods}

\subsection{Dataset Generation through Fragmentation and Recombination}

The molecular space used to construct the reaction network was generated from the principal electrolyte components: \ce{LiPF6}, DTD, EC, and EMC. A seeded set of experimentally established or chemically plausible decomposition products was also included to expand the accessible reaction space. The product seed set included \ce{Li2CO3}, \ce{LiF}, lithium ethylene dicarbonate (LEDC), lithium methyl carbonate (LMC), \ce{CO2}, \ce{Li2O}, \ce{LiOH}, \ce{Li2SO3}, \ce{Li2S2}, \ce{H2}, \ce{O2}, \ce{C2H4}, and \ce{LiPOF2}. Including both the initial electrolyte components and representative products in the molecular-generation workflow was intended to provide chemical connectivity between the reactant and product regions of the network and to ensure adequate coverage of solvent-, salt-, and DTD-derived chemistry.

Molecular fragmentation was performed using the graph-based procedure implemented in pymatgen, in which atoms and bonds are represented as graph nodes and edges, respectively.\cite{Ong2013} Fragmentation was carried out by removing a single bond edge from each parent molecular graph and generating the corresponding molecular fragments. All unique fragments accessible through depth-1 fragmentation, i.e., a single bond-cleavage step, were retained without further fragmentation of the resulting daughter species. The fragmentation procedure was applied independently to the initial reactants and seeded products, thereby generating a reactant-derived pool and a product-derived pool, respectively.

Within each pool, the parent species and their corresponding fragments were first recombined to generate larger molecular structures. The recombination products generated from the product-derived pool were then further recombined with the initial reactants and their fragments. Conversely, recombination products generated from the reactant-derived pool were further recombined with the seeded products and their fragments. This procedure expanded the molecular space to include structures formed through combinations of reactant- and product-derived species.

\subsection{Electronic Structure Calculations}

The molecular structures generated in this work were first preoptimized using PySCF with the $\omega$B97X functional and the def2-TZVPPD basis set.\cite{pyscf2020} The resulting structures were then further optimized in Q-Chem using $\omega$B97X-V/def2-SVPD.\cite{Shao17012015,C3CP54374A} Vibrational-frequency calculations were subsequently performed at the $\omega$B97X-V/def2-TZVPPD level,\cite{B508541A} with solvation effects treated using the SMD implicit-solvation model.\cite{smd2009}

The SMD solvent environment was parameterized to approximate the EC/EMC electrolyte used in this study. A dielectric constant of $\varepsilon = 18.5$ was employed to represent an EC/EMC mixture (3:7 by mass), consistent with the treatment adopted in previous reaction-network studies of lithium-ion battery electrolytes.\cite{SpotteSmith2021,Barter2023} The resulting calculations provided the optimized geometries and thermochemical quantities used for reaction-network construction, including electronic energies, zero-point energies, enthalpies, entropies, and Gibbs free energies. Natural bond orbital (NBO) analyses were additionally performed at the same $\omega$B97X-V/def2-TZVPPD/SMD level to characterize charge distribution, radical character, bonding environments, and Li coordination.\cite{Glendening2013NBO}

\begin{figure}[htbp]
\centering
\includegraphics[width=\linewidth]{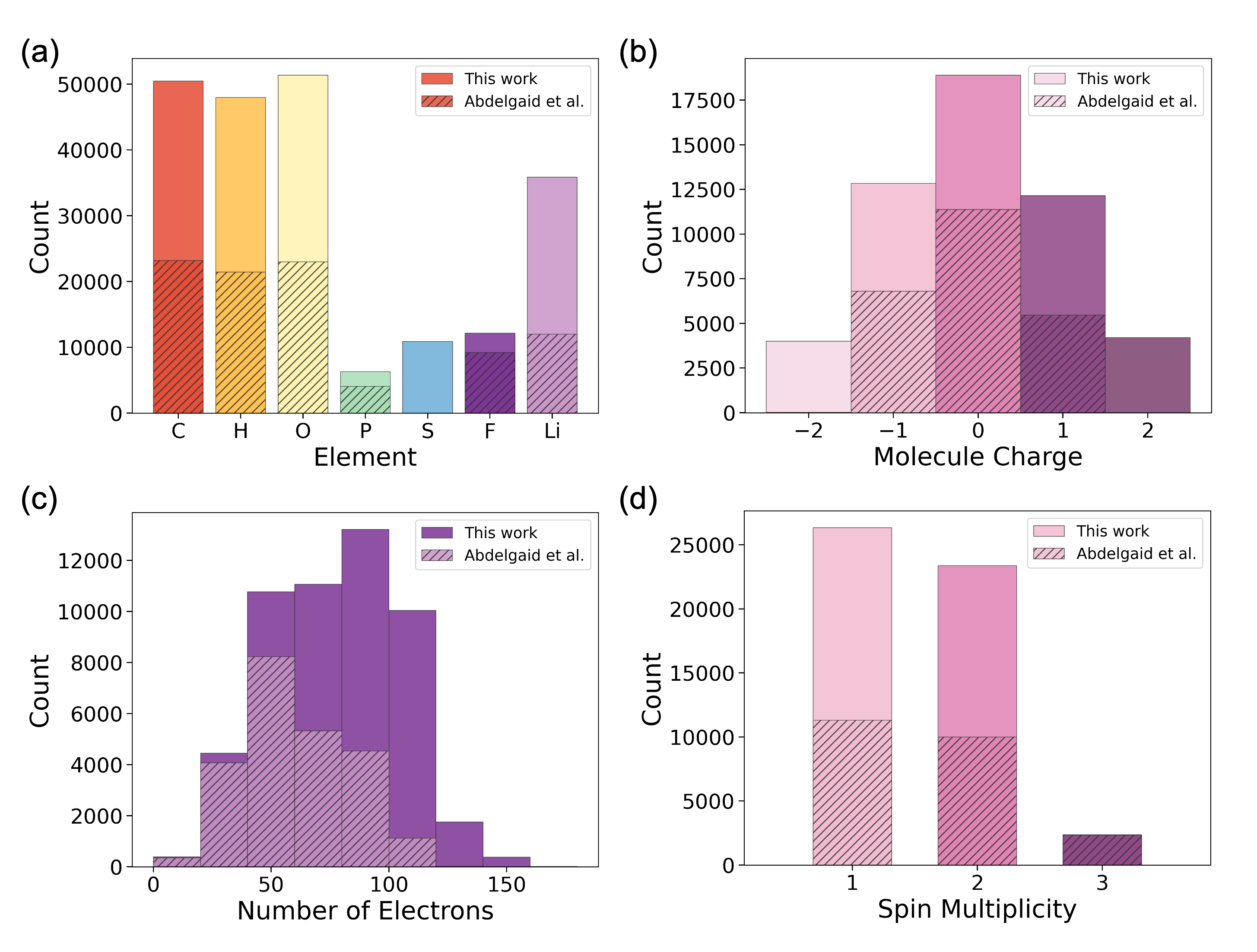}
\caption{Comparison of the molecular dataset constructed in this work with the dataset reported by Abdelgaid et al.\cite{mona2026} The present dataset contains 52,076 molecular structures, including 10,582 sulfur-containing structures introduced through DTD chemistry, and extends the sampled molecular space toward larger and more highly charged species associated with additive--solvent recombination chemistry.}
\label{fig:dataset_comparison}
\end{figure}

Following the high-throughput electronic-structure calculations, the resulting molecular pool was augmented with species from the molecular dataset reported by Abdelgaid et al.\cite{mona2026} that were not already represented in the generated molecular space. After merging the two molecular sets and removing duplicate entries, the final molecular dataset contained 52,076 structures spanning solvent-, salt-, and DTD-derived chemistry. Among these structures, 10,582 contain sulfur and originate from the expanded DTD-containing chemical space. The dataset is more than twice the size of that used in the recent battery eCRN study by Abdelgaid et al.,\cite{mona2026} whose dataset contained no sulfur-containing structures. Additional comparisons of molecular size, formal charge, and electron-count distributions are shown in Figure~\ref{fig:dataset_comparison}.

\FloatBarrier

\subsection{Electrochemical Reaction Network Construction}

To construct the electrochemical reaction network, the 52,076-structure molecular dataset was subjected to a series of species-level filters adapted from the framework introduced by Barter and co-workers.\cite{Barter2023} Species were excluded if they (i) contained a metal center assigned a neutral or negative charge by NBO analysis, (ii) consisted of two or more disconnected molecular fragments, or (iii) formed metal-centered complexes in which multiple nonmetal fragments were connected only through coordination to the metal center. Species with formal charges outside the range $-2$ to $+2$ were also excluded. After eCRN species-level filtering, 24,343 species remained for reaction enumeration.

The retained species were then exhaustively combined to generate atom-balanced reactions, followed by reaction-level filtering using the same framework. Among the reaction-level filters applied, reactions were excluded if they (i) were endergonic under the adopted thermochemical model ($\Delta G > 0$ eV), (ii) involved oxidation or reduction by more than one electron ($|\Delta q|>1$), (iii) contained spectator species that did not directly participate in the chemical transformation, or (iv) required changes in more than two covalent bonds within a single elementary step. All remaining reaction-level filters followed the default filtering scheme without further modification. These criteria restricted the enumerated network predominantly to thermodynamically favorable transformations for subsequent stochastic sampling. After reaction-level filtering, the final eCRN contained 402,152,220 reactions connecting 24,343 species. Molecular species define the network nodes, while the retained reactions connect the corresponding reactant and product states.

Beyond these general filtering criteria, additional system-specific modifications were introduced to account for the known reduction chemistry of DTD and the thermochemistry of Li-coordinated species. Reduction of DTD is known to induce S--O bond cleavage followed by ring opening.\cite{Lee2024DTD} The corresponding reduction-induced ring-opening reaction was therefore explicitly included in the reaction network, ensuring that ring-opened DTD-derived intermediates were accessible for subsequent DTD--solvent cross-reactions.

For the thermochemical treatment of Li-coordinated species, we followed the lithium correction scheme introduced in previous reaction-network studies to account for lithium-coordination effects that are not fully captured by the implicit-solvation treatment. In the present work, the magnitude of this correction was adjusted to $-0.30$ eV based on Li${^+}$DTD coordination and was applied uniformly to all Li-coordinated species, including Li${^+}$EC and Li${^+}$EMC.

Reduction potentials referenced to \ce{Li/Li+} were evaluated as

\begin{equation}
E_{\mathrm{red}}
=
-\left(G_{\mathrm{red}}-G_{\mathrm{nonred}}\right)-1.4\ \mathrm{V},
\label{eq:reduction-potential}
\end{equation}

where $G_{\mathrm{red}}$ and $G_{\mathrm{nonred}}$ are the corrected free energies of the one-electron-reduced and corresponding non-reduced states, respectively, expressed in eV. With this treatment, the calculated reduction potentials reproduce the experimentally observed ordering of Li${^+}$DTD ($1.66$ V) $>$ Li${^+}$EC ($0.65$ V) $>$ Li${^+}$EMC ($0.62$ V), in qualitative agreement with previously reported electrochemical reduction potentials (Table~\ref{tab:reduction_potential_comparison}).\cite{Hall2017DTD,Xia2016EMC}

\begin{table}[htbp]
\centering
\caption{Comparison of calculated and experimentally reported reduction potentials for Li-coordinated DTD, EC, and EMC. All potentials are reported versus Li/Li$^{+}$.}
\label{tab:reduction_potential_comparison}
\begin{tabular}{lccc}
\hline
Species & This work (V) & Experiment (V) & Reference \\
\hline
LiDTD  & 1.66 & $\sim$1.3--1.4 & \cite{Hall2017DTD} \\
LiEC   & 0.65 & $\sim$0.75     & \cite{Xia2016EMC} \\
LiEMC  & 0.62 & $\sim$0.45     & \cite{Xia2016EMC} \\
\hline
\end{tabular}
\end{table}

\FloatBarrier

\subsection{Reaction Network Monte Carlo Simulations}

Using the constructed reaction network, we performed stochastic Reaction Network Monte Carlo (RNMC) simulations using the framework developed by Zichi et al., which provides a scalable parallel implementation of Gillespie's direct stochastic simulation algorithm.\cite{Zichi2024,Gillespie1977} RNMC was used primarily as a stochastic network-sampling method to identify reactions and formation pathways that are repeatedly accessed from the initial electrolyte composition. Because approximate rate coefficients were employed for the majority of the enumerated reactions, the simulations were not interpreted as providing quantitative reaction timescales or absolute product distributions.

Each simulation was initialized with 30 \ce{Li+} ions, 30 \ce{PF6-} ions, 10 EC molecules, 20 EMC molecules, and 30 DTD molecules. The initial composition was selected to provide sufficient sampling of DTD-derived and solvent-derived reaction chemistry rather than to quantitatively reproduce the experimental electrolyte composition. The EC-to-EMC composition was selected to reflect the 3:7 solvent mass ratio used experimentally. The electrochemical system was treated within a grand-canonical framework, with the electrode represented as an electron reservoir and the applied potential controlled through the electron chemical potential. Simulations were conducted at 298.15 K and 0.0 V versus Li/Li$^+$.

The RNMC analysis was performed in two stages to approximately account for the loss of volatile products from the liquid-phase reaction network. First, 50,000 exploratory trajectories were performed using the original reaction network. Among the species sampled during these trajectories, ionic and Li-containing species were excluded from volatile-product screening because they are expected to remain preferentially stabilized in the electrolyte phase rather than partition into the gas phase. The remaining neutral, Li-free, closed-shell species were subsequently evaluated for their solubility in EC/EMC.

Species with calculated solubilities below 6 M were classified as potentially volatile using a conservative screening criterion. Because first-principles gas-solubility predictions in concentrated electrolytes remain highly uncertain, this criterion was intended only to identify species with appreciable propensity to leave the liquid phase rather than to provide quantitative predictions of gas concentrations or evolution yields.

In the second-stage RNMC simulations, reactions that formed these potentially volatile species were retained, whereas subsequent reactions in which a volatile species appeared as a reactant were excluded. Thus, once formed, a volatile species could accumulate but could not be consumed through further unimolecular or bimolecular reactions, effectively treating gas evolution as an irreversible sink from the liquid-phase reaction network. Using this gas-evolution-adjusted eCRN, 50,000 independent RNMC trajectories of at most 400 reaction steps were performed to identify accumulated products and candidate volatile species.

During each trajectory, reaction events were selected probabilistically according to the supplied rate coefficients. Because the eCRN contains a prohibitively large number of candidate reactions, explicit transition-state calculations were not feasible for every enumerated reaction. The stochastic sampling therefore employed approximate rate coefficients to enable broad exploration of the reaction network. Unimolecular reactions were assigned a common reference rate, whereas bimolecular reaction rates were scaled by the effective volume as \(k/V_{\mathrm{eff}}\), where \(k\) is the reference rate constant and \(V_{\mathrm{eff}}\) denotes the effective volume used in the bimolecular propensity calculation.

\begin{figure}[htbp]
\centering
\includegraphics[width=\linewidth]{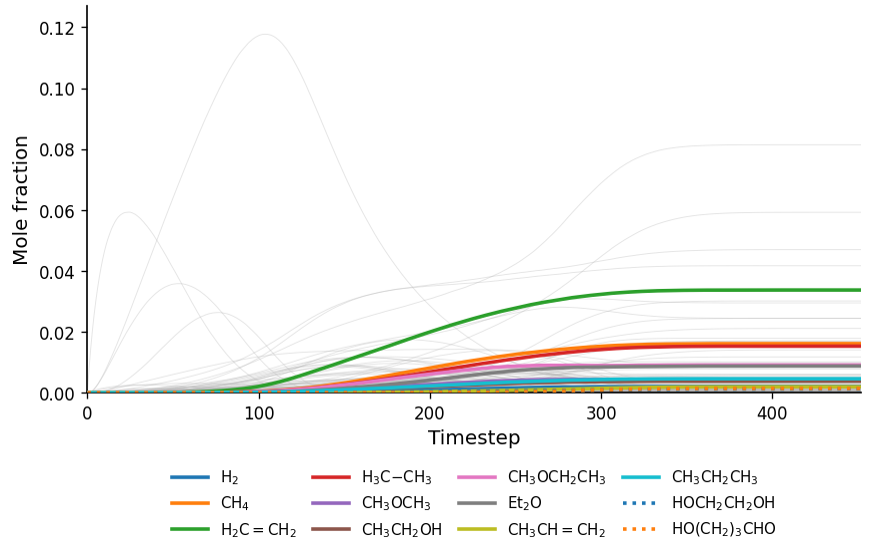}
\caption{Stepwise averaged species populations obtained from 50,000 second-stage RNMC trajectories using the gas-evolution-adjusted eCRN. Candidate volatile products identified by the eCRN analysis are highlighted.}
\label{fig:rnmc_trajectories}
\end{figure}

Stepwise averaged trajectories were obtained by averaging species populations across all trajectories at each reaction step. The resulting curves showed clear convergence by the end of the simulations (Figure~\ref{fig:rnmc_trajectories}).

\FloatBarrier

\subsection{Estimation of Solubility in EC/EMC}

For the 375 neutral, Li-free, closed-shell species selected from the first-stage RNMC sampling, liquid--vapor solubility limits in the EC/EMC solvent mixture were estimated according to

\begin{equation}
S_{\mathrm{EC/EMC}}
=
\frac{P_{\mathrm{vap}}}{P^{\circ}}
\exp\left(
-\frac{\Delta G_{\mathrm{solv}}}{RT}
\right),
\label{eq:solubility}
\end{equation}

where $S_{\mathrm{EC/EMC}}$ is the estimated saturation concentration of the solute in the liquid EC/EMC mixture, $P_{\mathrm{vap}}$ is the solute vapor pressure, and $P^{\circ}$ is the pressure corresponding to an ideal-gas concentration of 1 M at the temperature of interest ($P^{\circ}=24.45$ atm at 298.15 K). Here, $R$ is the ideal-gas constant, $T$ is the absolute temperature, and $\Delta G_{\mathrm{solv}}$ is the free energy of solvation in the EC/EMC solvent environment. The expression assumes ideal behavior in both the gas and liquid phases.

The saturation vapor pressures of all species included in the solubility analysis were estimated using the SIMPOL group-contribution method as implemented in the VaPOrS package.\cite{egusphere-2025-2564} VaPOrS identifies the functional groups present in each species directly from its SMILES representation and evaluates their temperature-dependent contributions to the pure-component saturation vapor pressure. Solvation free energies were calculated at the $\omega$B97X-V/def2-TZVPPD/SMD level. The SMD parameters were consistent with the thermochemical calculations used for construction of the reaction network.

The effects of dissolved \ce{LiPF6} and other electrolyte species on activity coefficients and vapor--liquid equilibrium were neglected, with the solvent treated as an idealized EC/EMC organic liquid. First-principles prediction of gas solubility in concentrated battery electrolytes remains highly challenging. Therefore, the calculated solubility limits were used only as a qualitative screening criterion to distinguish species likely to remain dissolved from those with appreciable propensity to partition into the gas phase, rather than as quantitative predictions of gas concentrations or evolution yields.

\subsection{Identification of eCRN Products}

Reaction-network products were identified from the ensemble-averaged second-stage RNMC trajectories using the criteria described below. These species should be interpreted as products favored by the topology, thermodynamics, and stochastic sampling of the constructed eCRN rather than as a direct prediction of the quantitative product distribution of the experimental electrolyte. Nevertheless, previous applications to lithium-ion battery electrolyte networks have shown substantial correspondence between products accumulated in eCRN simulations and species detected experimentally.\cite{Barter2023}

Following previous work,\cite{Barter2023,SpotteSmith2023,mona2026} a species was classified as an eCRN product if (i) its formation-to-consumption event ratio was at least 1.5, (ii) its mean final-state population was at least 0.1, and (iii) it was accessible through at least one formation pathway with a total pathway cost below 10. The pathway costs were evaluated using the previously established thermodynamic cost function. Open-shell species were excluded from the final eCRN-product set because they were interpreted as reactive intermediates rather than accumulated products. Because the finite RNMC trajectories do not guarantee complete consumption of every reactive intermediate, some radical species can retain nonzero populations at the end of the simulations and were therefore removed during product identification.

\begin{figure}[htbp]
\centering
\includegraphics[width=\linewidth]{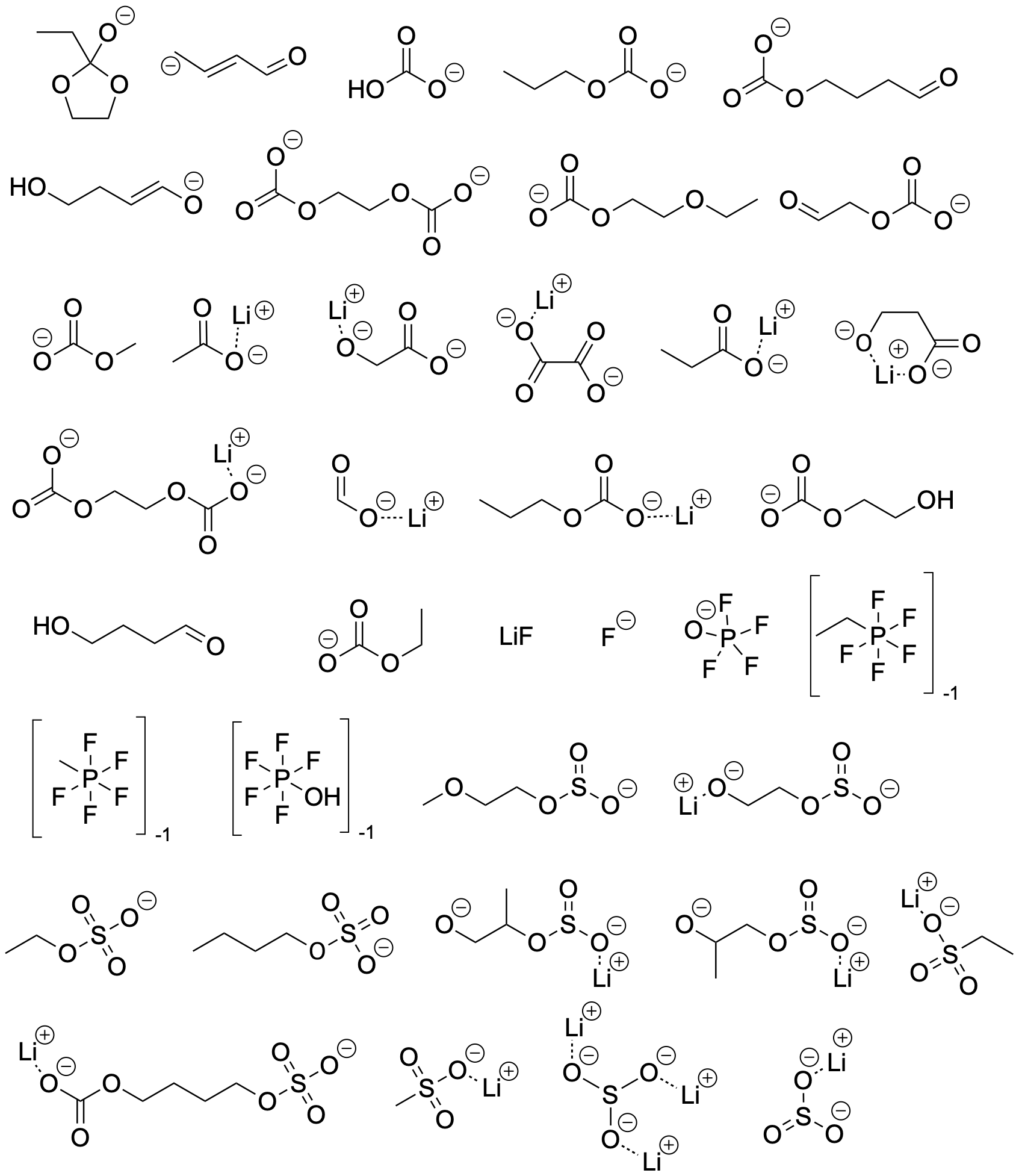}
\caption{The 38 eCRN products excluded from subsequent volatile-product screening based on their charge state or Li content.}
\label{fig:excluded_network_products}
\end{figure}

A total of 53 species satisfied the eCRN-product criteria. Among these, 15 were neutral and Li-free and were retained for final volatile-product analysis. The remaining 38 products were excluded from volatile-product screening based on their charge state or Li content and are shown in Figure~\ref{fig:excluded_network_products}.

\FloatBarrier

\subsection{Transition-State and Reaction-Barrier Calculations}

Transition-state searches were performed using the double-ended growing string method as implemented in pyGSM,\cite{pygsm_reference} with electronic-structure calculations carried out using Q-Chem.\cite{Shao17012015} Reactant and product geometries were used as the endpoints of each reaction path, and growing-string calculations were performed at the $\omega$B97M-V\cite{Mardirossian2014}/def2-SVPD level with implicit solvation. The highest-energy image from each converged string was subsequently refined using the eigenvector-following method at the same level of theory. Harmonic vibrational-frequency and intrinsic reaction coordinate (IRC) calculations were then performed at the $\omega$B97M-V/def2-SVPD level. Transition states were retained only when they exhibited a single imaginary frequency corresponding to the intended reaction coordinate and the IRC connected the expected reactant and product states.

The validated transition states were subsequently reoptimized at the $\omega$B97X-V/def2-TZVPPD level and further examined by frequency and IRC calculations at the same level. When the higher-level transition-state optimization and IRC validation were successful, the corresponding free energies were evaluated entirely at the $\omega$B97X-V/def2-TZVPPD level. When the higher-level refinement did not retain the intended transition state, the electronic-energy contribution was evaluated at the $\omega$B97X-V/def2-TZVPPD level, while the vibrational and thermal free-energy corrections were taken from the validated $\omega$B97M-V/def2-SVPD calculation.

Activation free energies were calculated as

\begin{equation}
\Delta G^{\ddagger}
=
G_{\mathrm{TS}}
-
\sum_i G_{\mathrm{R},i},
\label{eq:activation-free-energy}
\end{equation}

where $G_{\mathrm{TS}}$ is the free energy of the transition state and $G_{\mathrm{R},i}$ is the free energy of each isolated reactant. Thus, all reported activation free energies are referenced to isolated reactants using an infinite-separation approximation rather than to a pre-reactive complex.

\subsection{Gas Chromatography Measurements}

Gas-evolution experiments were performed using sealed 4 Ah graphite/LFP pouch cells with 22--23 electrode layers. The cells contained EC/EMC (3:7 by mass) electrolyte with 1 M \ce{LiPF6} and DTD concentrations of 0, 2, and 4 wt\%. DTD concentration was defined relative to the EC/EMC solvent mass rather than the total electrolyte mass. Each pouch cell was equipped with a gas-tight sampling port, septum, or valve. Cells were charged at C/20 to 3.3 V at 40 °C. Gas was sampled once, 24 h after the cell reached 3.3 V; no interim gas measurements were collected. For sampling, a known volume of argon was introduced into the cell and the displaced headspace gas was withdrawn with a gas-tight syringe. The injected argon volume, withdrawn gas volume, and time elapsed after charging were recorded for every cell.

Headspace gases were analyzed by GC using an Agilent 7890A instrument equipped with thermal-conductivity (TCD) and flame-ionization detectors (FID). The target gas panel included \ce{H2}, \ce{CO}, \ce{CO2}, \ce{CH4}, \ce{C2H6}, \ce{C2H4}, \ce{C3H8}, \ce{C3H6}, and dimethyl ether. \ce{CH3OH} and \ce{CH2CHOH} were not included in the analytical panel and could not be evaluated using the present GC configuration. Gas compositions were reported as normalized relative abundances of detected components. The argon dilution introduced during sampling was accounted for using the recorded injection and withdrawal volumes.

\begin{figure}[htbp]
\centering
\includegraphics[width=\linewidth]{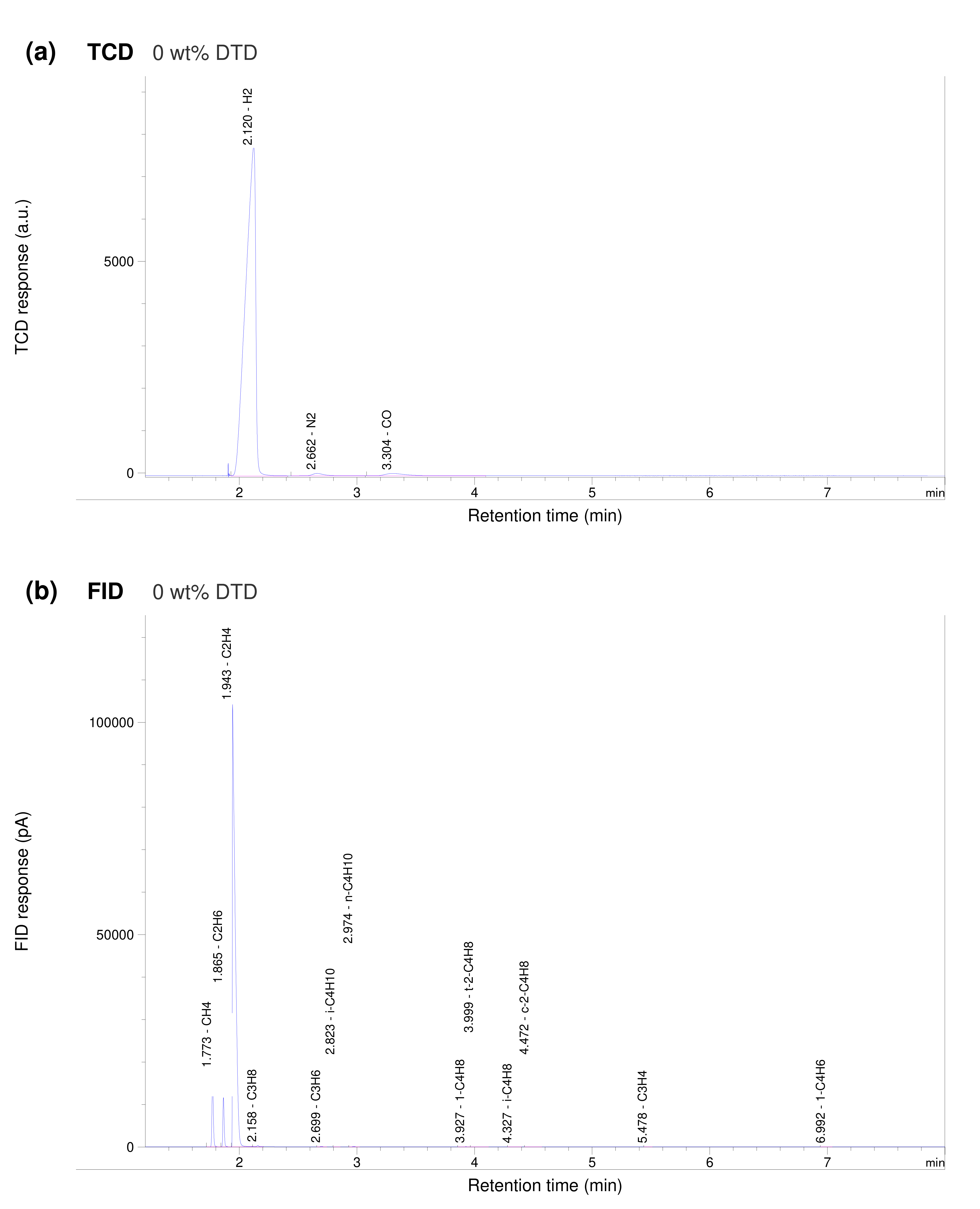}
\caption{(a) TCD and (b) FID chromatograms of gases collected from the 0 wt\% DTD cell.}
\label{fig:gc_0dtd}
\end{figure}

\begin{figure}[htbp]
\centering
\includegraphics[width=\linewidth]{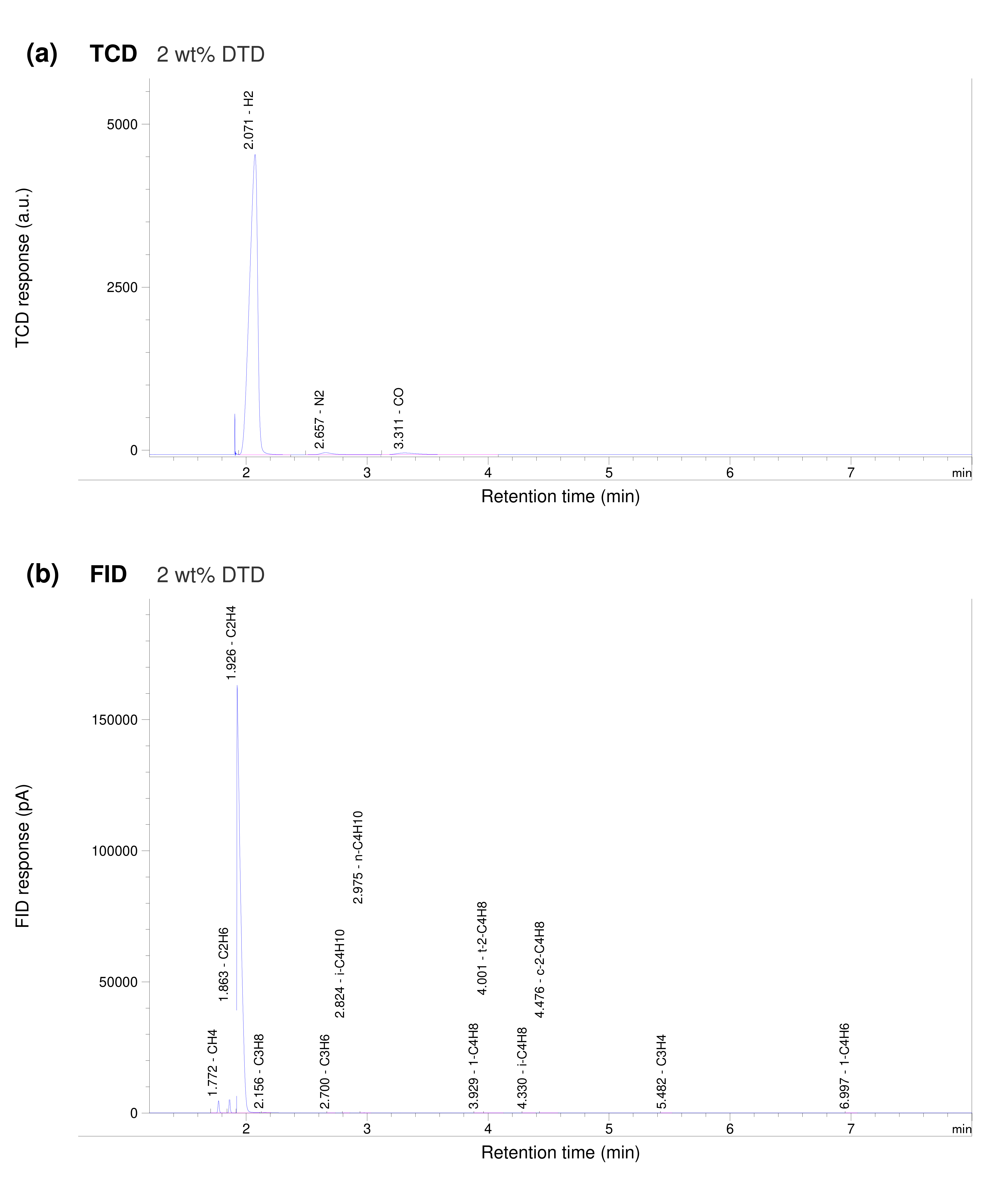}
\caption{(a) TCD and (b) FID chromatograms of gases collected from the 2 wt\% DTD cell.}
\label{fig:gc_2dtd}
\end{figure}

\begin{figure}[htbp]
\centering
\includegraphics[width=\linewidth]{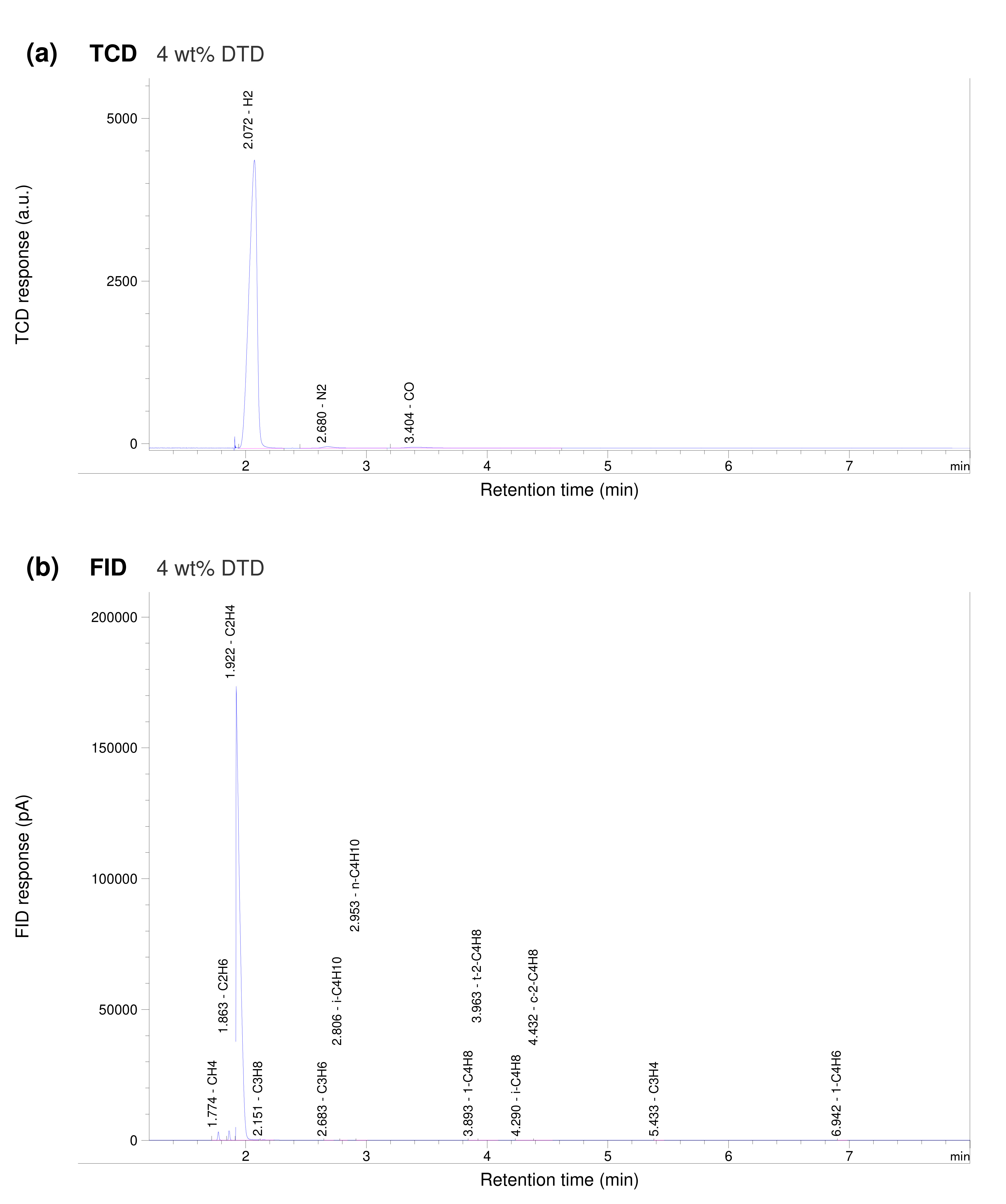}
\caption{(a) TCD and (b) FID chromatograms of gases collected from the 4 wt\% DTD cell.}
\label{fig:gc_4dtd}
\end{figure}

The prior gas-bag analytical method used an initial 50 °C hold for 1 min, a 15 °C/min ramp to 160 °C, a 6 min final hold, and a total run time of 14.3 min. The corresponding TCD and FID chromatograms for the 0, 2, and 4 wt\% DTD cells are shown in Figures~\ref{fig:gc_0dtd}--\ref{fig:gc_4dtd}.

\FloatBarrier

\section{Additional Reaction-Mechanism Analysis}

Additional gas-forming pathways were characterized to compare their kinetic accessibility with the principal mechanisms discussed in the main text. Intermediate labels are consistent across the main-text and Supporting Information figures, and S1--S16 denote the individual reactions shown below.

\subsection{Alternative Ethylene-Forming Pathways}

\begin{figure}[htbp]
\centering
\includegraphics[width=\linewidth]{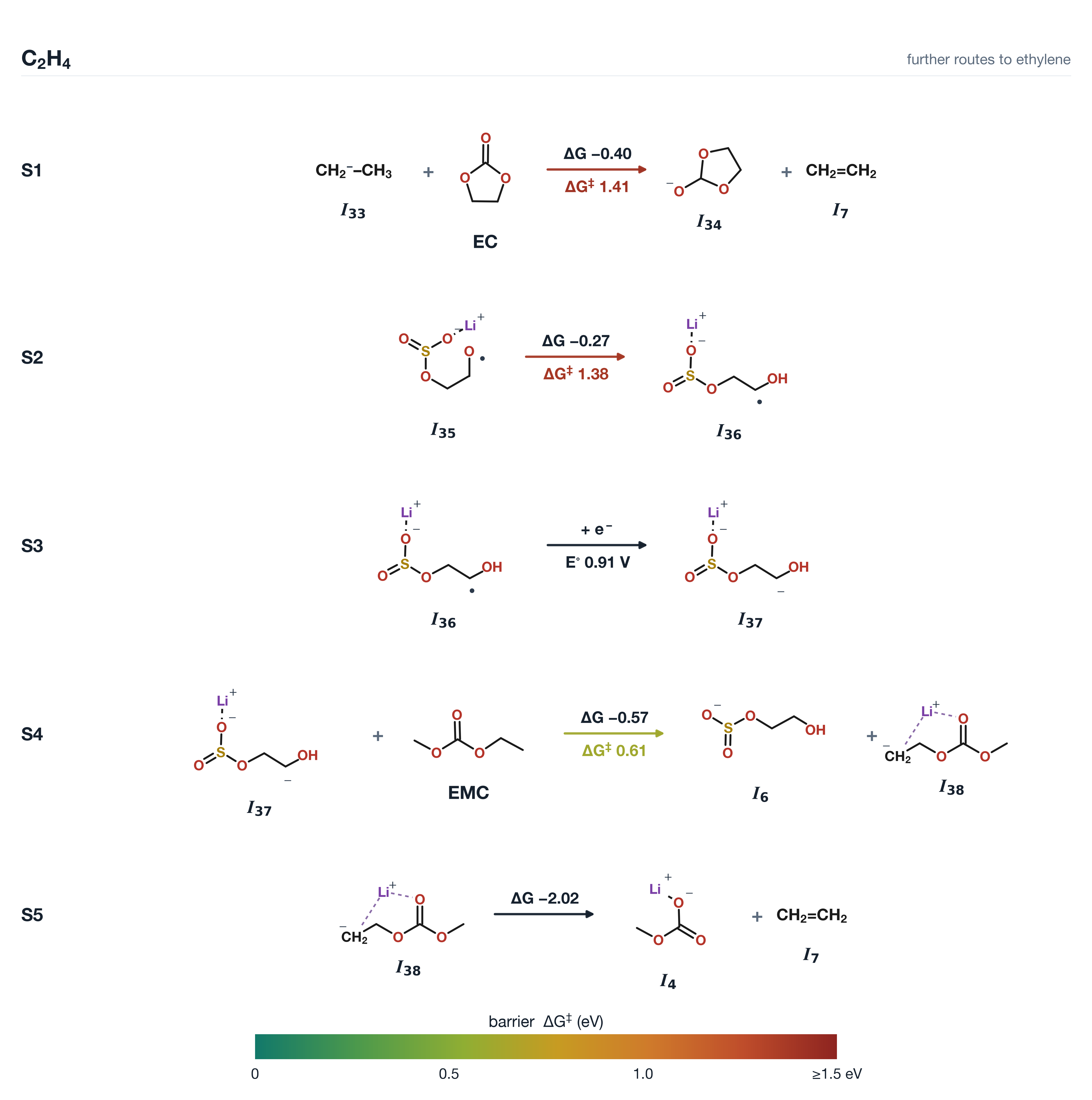}
\caption{Additional ethylene-forming pathways. Reaction free energies (\(\Delta G\), eV), activation free energies (\(\Delta G^{\ddagger}\), eV), and reduction potentials (\(E^{\circ}\), V) are indicated where available. Arrow colors denote activation free-energy barriers. }
\label{fig:additional_ethylene}
\end{figure}

Two additional routes to \ce{C2H4} were examined (Figure~\ref{fig:additional_ethylene}). In reaction S1, the ethyl anion \(I_{33}\) transfers hydrogen to EC, producing \(I_{34}\) and \ce{C2H4} \(I_{7}\) with a barrier of 1.41 eV (\(I_{33}+\mathrm{EC}\rightarrow I_{34}+I_{7}\)). This reaction involves an anionic ethyl intermediate, distinct from the ethyl radical involved in the low-barrier DTD-mediated pathway discussed in the main text.

A separate DTD-derived sequence proceeds through reactions S2--S5. Intramolecular hydrogen transfer in the Li-coordinated, ring-opened DTD intermediate \(I_{35}\) generates \(I_{36}\) with a barrier of 1.38 eV (S2). Subsequent one-electron reduction forms \(I_{37}\), with a reduction potential of 0.91 V (S3). Hydrogen transfer from EMC to \(I_{37}\) then produces the hydroxyalkyl sulfite \(I_{6}\) and the Li-coordinated intermediate \(I_{38}\), with a barrier of 0.61 eV (\(I_{37}+\mathrm{EMC}\rightarrow I_{6}+I_{38}\), S4). The resulting \(I_{38}\) undergoes barrierless fragmentation to lithium methyl carbonate \(I_{4}\) and \ce{C2H4}, with a reaction free energy of \(-2.02\) eV (S5). Access to this sequence is limited primarily by the initial intramolecular hydrogen-transfer barrier, despite the lower barrier of the subsequent hydrogen-transfer step and the barrierless final fragmentation.

\FloatBarrier

\subsection{Alternative Ethane-Forming Pathways and EC-Derived CO Formation}

\begin{figure}[htbp]
\centering
\includegraphics[width=\linewidth,
    height=0.95\textheight,
    keepaspectratio]{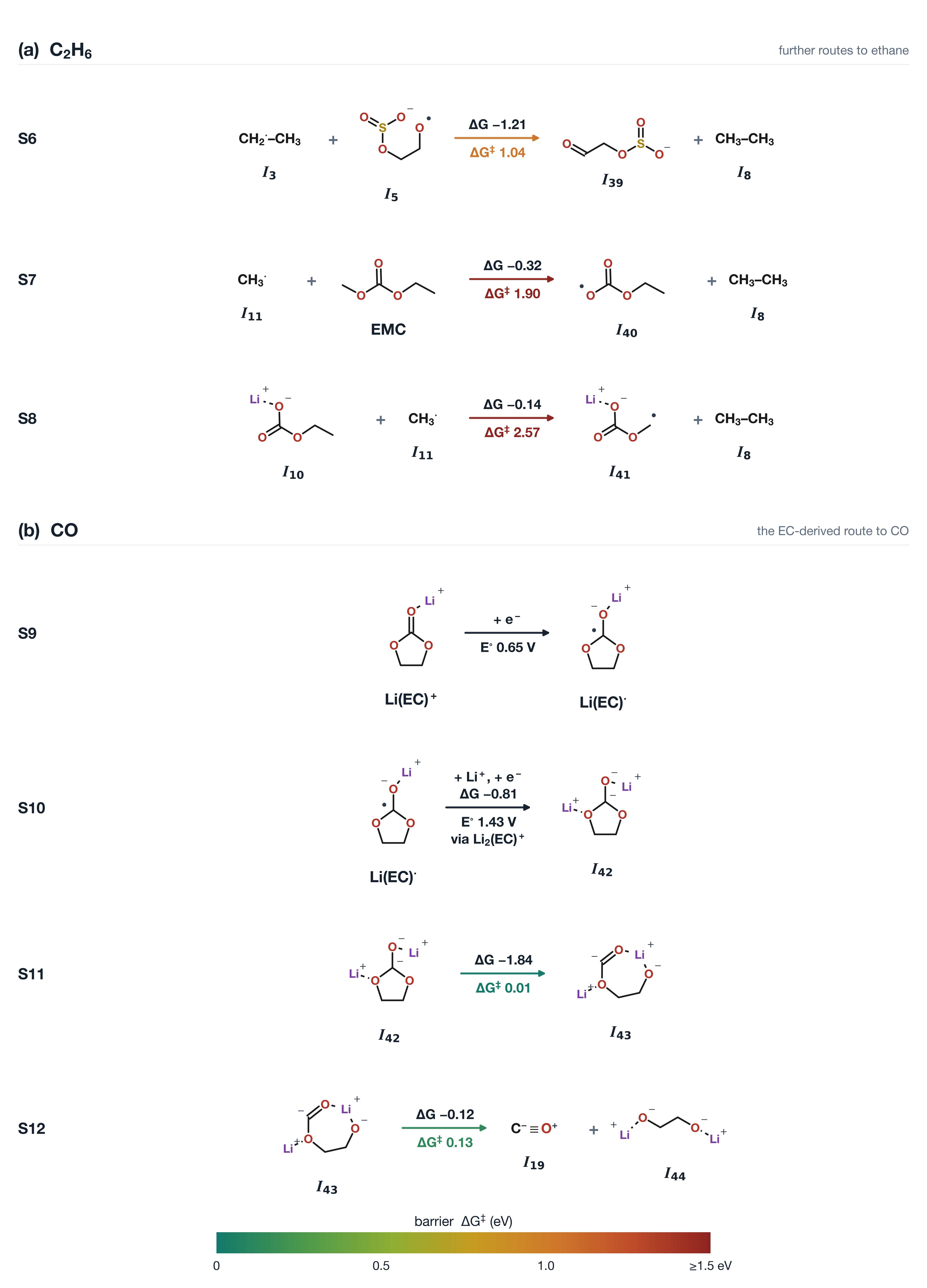}
\caption{Additional reaction pathways for (a) ethane formation (b) CO formation. Reaction free energies (\(\Delta G\), eV), activation free energies (\(\Delta G^{\ddagger}\), eV), and reduction potentials (\(E^{\circ}\), V) are indicated. Arrow colors denote activation free-energy barriers.}
\label{fig:additional_ethane_co}
\end{figure}

Additional ethane-forming reactions are shown in Figure~\ref{fig:additional_ethane_co}a. The LiEMC-derived ethyl radical \(I_{3}\) abstracts hydrogen from ring-opened DTD${^-}$ \(I_{5}\), yielding \(I_{39}\) and \ce{C2H6} \(I_{8}\) with a barrier of 1.04 eV (\(I_{3}+I_{5}\rightarrow I_{39}+I_{8}\), S6). This barrier is comparable to the 0.98 eV barrier for hydrogen abstraction from EMC discussed in the main text. Alternative ethane-forming reactions involve the methyl radical \(I_{11}\) reacting with EMC or lithium ethyl carbonate \(I_{10}\), producing \(I_{40}\) or \(I_{41}\), respectively, together with \ce{C2H6} (S7--S8). Their barriers of 1.90 and 2.57 eV are substantially higher than those of the examined ethyl-radical-mediated pathways.

The EC-derived pathway to \ce{CO} is shown in Figure~\ref{fig:additional_ethane_co}b. One-electron reduction of Li-coordinated EC occurs at a reduction potential of 0.65 V (S9). Additional Li coordination and a second reduction generate the reduced dilithiated intermediate \(I_{42}\), with a coordination free energy of \(-0.81\) eV and a second reduction potential of 1.43 V (S10). Ring opening of \(I_{42}\) produces \(I_{43}\) with a barrier of 0.01 eV (S11), followed by fragmentation to \ce{CO} \(I_{19}\) and dilithium ethylene glycolate \(I_{44}\) with a barrier of 0.13 eV (S12). This sequence does not involve DTD directly and complements the EMC-derived CO-forming pathways discussed in the main text.

\FloatBarrier

\subsection{Additional Methane-, Methanol-, and Vinyl-Alcohol-Forming Pathways}

\begin{figure}[htbp]
\centering
\includegraphics[width=\linewidth]{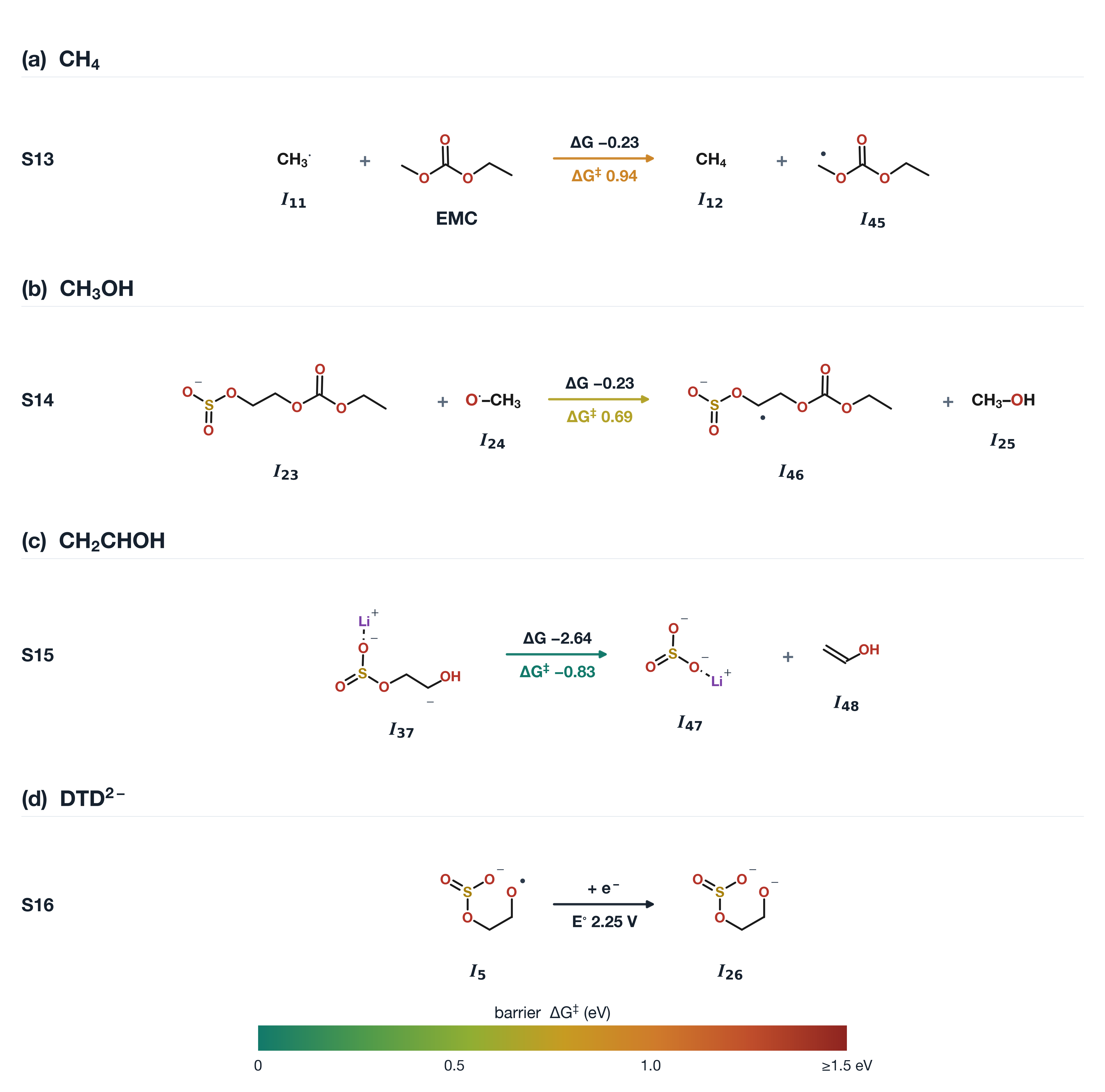}
\caption{Additional DFT-refined pathways for (a) methane formation, (b) methanol formation, and (c) vinyl alcohol formation. Reaction free energies (\(\Delta G\), eV) and activation free energies (\(\Delta G^{\ddagger}\), eV) are indicated. Arrow colors denote activation free-energy barriers.}
\label{fig:additional_methane_alcohols}
\end{figure}

An additional methane-forming pathway involves hydrogen abstraction by the methyl radical \(I_{11}\) from EMC, producing \ce{CH4} \(I_{12}\) and the dehydrogenated EMC \(I_{45}\) with a barrier of 0.94 eV (\(I_{11}+\mathrm{EMC}\rightarrow I_{12}+I_{45}\), Figure~\ref{fig:additional_methane_alcohols}a, S13). Hydrogen is abstracted from the methyl group of EMC, whereas the 0.86 eV pathway discussed in the main text involves hydrogen abstraction from its ethyl group. Both barriers are comparable to the 0.93 eV barrier for hydrogen abstraction from neutral DTD.

For \ce{CH3OH}, the methoxy radical \(I_{24}\) abstracts hydrogen from the DTD--EMC coupled intermediate \(I_{23}\), yielding \ce{CH3OH} \(I_{25}\) and the radical intermediate \(I_{46}\) with a barrier of 0.69 eV (\(I_{23}+I_{24}\rightarrow I_{46}+I_{25}\), Figure~\ref{fig:additional_methane_alcohols}b, S14). This provides an alternative to hydrogen abstraction from EMC, which has a barrier of 0.83 eV in the main-text coupling scheme. Both methanol-forming routes depend on the access to the methoxy radical through the DTD--EMC sequence with an initial addition barrier of 2.98 eV. The examined sequences are therefore limited primarily by precursor formation rather than the subsequent hydrogen-transfer steps.

The examined vinyl-alcohol-forming sequence shares the precursor chemistry of the alternative DTD-derived ethylene pathway. Intramolecular hydrogen transfer in \(I_{35}\), with a barrier of 1.38 eV, followed by one-electron reduction generates \(I_{37}\) (S2--S3). Fragmentation of \(I_{37}\) produces \(I_{47}\) and \ce{CH2CHOH} \(I_{48}\), with a reaction free energy of \(-2.64\) eV and a reported activation free energy of \(-0.83\) eV (Figure~\ref{fig:additional_methane_alcohols}c, S15). Thus, access to this sequence is limited primarily by the preceding precursor-forming hydrogen transfer rather than the final product-forming step.

\FloatBarrier

\bibliography{references}